\documentclass[longauth]{aa}

\usepackage{amsmath}
\usepackage[colorlinks,breaklinks]{hyperref}
\hypersetup{linkcolor=blue,citecolor=blue,filecolor=black,urlcolor=blue}
\usepackage{xcolor}
\usepackage{amssymb}
\usepackage{xspace}
\usepackage[dvipsnames]{xcolor}  

\usepackage{txfonts}
\usepackage{pdflscape}
\usepackage{comment}
\usepackage{orcidlink}
\usepackage{hyperref}
\usepackage{graphicx}
\usepackage{txfonts}
\usepackage{lipsum}
\usepackage{caption}
\usepackage{threeparttable}
\usepackage{siunitx}
\usepackage{placeins}

\usepackage{subcaption}         
\usepackage{lscape}             
\usepackage{placeins}           

\usepackage{xfp}

\newcommand{\kms}{km s$^{-1}$}
\newcommand{\SiII} {\ion{Si}{ii}}
\newcommand{\CaII} {\ion{Ca}{ii}}
\newcommand{\CII} {\ion{C}{ii}}
\newcommand{\OI} {\ion{O}{i}}
\newcommand{\zred}{0.003589}
\newcommand{\tzero}{61363.45}
\newcommand{\nick}{$^{56}$Ni}
\newcommand{\msun}{\mbox{M$_{\odot}$}}

\newcommand{\SALTx}{$-0.18\pm0.12$}
\newcommand{\SALTc}{$-0.058\pm0.028$}
\newcommand{\SALTmB}{$11.636\pm0.034$}
\newcommand{\SALTmu}{$31.02\pm0.15$}
\newcommand{\SALTD}{$15.9\pm1.1$} 
\newcommand{\TITANalpha}{$0.129\pm0.003$}  
\newcommand{\TITANbeta}{$2.231\pm0.028$}   

\newcommand{\SALTxfull}{$0.18^{+0.13}_{-0.12}$}
\newcommand{\SALTcfull}{$-0.045^{+0.015}_{-0.016}$}
\newcommand{\SALTmBfull}{$11.873\pm{0.019}$}
\newcommand{\SALTmufull}{$31.29\pm0.04$}
\newcommand{\SALTDfull}{$18.14\pm0.30$} 

\newcommand{\phase}[1]{%
  $\num[round-mode=places, round-precision=2, round-pad=true]{%
    \fpeval{(#1-\tzero)/(1+\zred)}%
  }$%
}
\newcommand{\absphase}[1]{%
  $\num[round-mode=places, round-precision=2, round-pad=true]{%
    \fpeval{abs(#1-\tzero)/(1+\zred)}%
  }$%
}
\newcommand{\tfl}{61345.15}
\newcommand{\phasetfl}[1]{%
  $\num[round-mode=places, round-precision=2, round-pad=true]{%
    \fpeval{abs(#1-\tfl)/(1+\zred)}%
  }$%
}

\begin{document}

   \title{SN 2026ahvu: Very early observations of a Type Ia supernova in NGC 1433}
\author{
    Ravi Seth\corrauth{rseth@tcd.ie}\inst{1}\orcidlink{0009-0002-9068-4006}
    \and Tomás E.~Müller-Bravo\inst{1,2}\orcidlink{0000-0003-3939-7167}
    \and Umut Burgaz\inst{1}\orcidlink{0000-0003-0126-3999}
    \and Kate Maguire\inst{1}\orcidlink{0000-0002-9770-3508}
    \and Jacco H.~Terwel\inst{1}\orcidlink{0000-0001-9834-3439}
    \and Christine E.~Collins\inst{1}\orcidlink{0000-0002-0313-7817}
    \and Stephen J.~Smartt\inst{3,4}\orcidlink{0000-0002-8229-1731}
    \and Chang Liu\inst{3}\orcidlink{0000-0002-7866-4531}
    \and Joe Lyman\inst{5}\orcidlink{0000-0002-3464-0642}
    \and Erasmo Marcozzi\inst{1}\orcidlink{0009-0002-6676-2828}
    \and Cillian O'Donnell\inst{1}\orcidlink{0009-0007-5034-6420}
    \and Nabeel Rehemtulla\inst{6,7,8}\orcidlink{0000-0002-5683-2389}
    \and Kendall Ackley\inst{5}\orcidlink{0000-0002-8648-0767}
    \and Joseph P.~Anderson\inst{9}\orcidlink{0000-0003-0227-3451}
    \and Bastian Ayala Inostroza\inst{10}\orcidlink{0009-0002-2564-1069}
    \and Edward Charleton\inst{11}\orcidlink{0000-0003-1704-5451}
    \and Larry Denneau\inst{12}
    \and Simon de Wet\inst{13}\orcidlink{0000-0003-2449-1329}
    \and Nicolas Erasmus\inst{14,15}\orcidlink{0000-0002-9986-3898}
    \and Emanuel Gafton\inst{12}\orcidlink{0000-0003-0781-6638}
    \and Lluís Galbany\inst{16,17}\orcidlink{0000-0002-1296-6887}
    \and Renato B.~Galleguillos\inst{18}\orcidlink{0000-0001-6065-5218}
    \and Anousha Greiveldinger\inst{19,20}\orcidlink{0009-0008-6389-9398}
    \and Wynn Jacobson-Galan\inst{21}\thanks{NASA Hubble Fellow}\orcidlink{0000-0002-3934-2644}
    \and Dan Jarvis\inst{22}\orcidlink{0009-0004-3067-2227}
    \and David Jones\inst{23}\orcidlink{0000-0002-6230-0151}
    \and Tom L.~Killestein\inst{5}\orcidlink{0000-0002-0440-9597}
    \and Robert Knop\inst{19,24}\orcidlink{0000-0002-3803-1641}
    \and Maggie L.~Li\inst{21}\orcidlink{0009-0001-6911-9144}
    \and Kenneth W.~Lin\inst{19,24}\orcidlink{0000-0001-8967-2281}
    \and Dylan Magill\inst{4,9}\orcidlink{0009-0000-6521-8842}
    \and Elijah G.~Marlin\inst{25}\orcidlink{0009-0003-4631-3184}
    \and Adam A.~Miller\inst{6,7,8}\orcidlink{0000-0001-9515-478X}
    \and Yukei Murakami\inst{26}\orcidlink{0000-0002-8342-3804}
    \and Matt Nicholl\inst{4}\orcidlink{0000-0002-2555-3192}
    \and Sigrid Nissen\inst{13}\orcidlink{0009-0001-3468-3386}
    \and Peter Nugent\inst{19,24}\orcidlink{0000-0002-3389-0586}
    \and Giuliano Pignata\inst{27}\orcidlink{0000-0003-0006-0188}
    \and Jonathan Pineda-García\inst{28}\orcidlink{0000-0003-0737-8463}
    \and Miika Pursiainen\inst{5}\orcidlink{0000-0003-4663-4300}
    \and Sam Rose\inst{21}\orcidlink{0000-0003-4725-4481}
    \and Rita P.~Santos\inst{9,29}\orcidlink{0009-0002-2952-7431}
    \and Brian P.~Schmidt\inst{30,31}\orcidlink{0000-0002-8538-9195}
    \and Miquel Serra-Ricart\inst{32,33,34}\orcidlink{0000-0002-2394-0711}
    \and Adam J.~Smith\inst{4}\orcidlink{0009-0007-9351-675X}
    \and Ken W.~Smith\inst{3,4}\orcidlink{0000-0001-9535-3199}
    \and Jesper Sollerman\inst{35}\orcidlink{0000-0003-1546-6615}
    \and Shubham Srivastav\inst{3}\orcidlink{0000-0003-4524-6883}
    \and Heloise Stevance\inst{3}\orcidlink{0000-0002-0504-4323}
    \and John Tonry\inst{12}
    \and Jack Tweddle\inst{3}\orcidlink{0009-0004-5681-545X}
    \and Maria Vincenzi\inst{3}
    \and Lin Yan\inst{21}\orcidlink{0000-0003-1710-9339}
    \and David R.~Young\inst{4}\orcidlink{0000-0002-1229-2499}
}
\institute{
    School of Physics, Trinity College Dublin, College Green, Dublin 2, Ireland
    \and Instituto de Ciencias Exactas y Naturales (ICEN), Universidad Arturo Prat, Chile
    \and Department of Physics, University of Oxford, Denys Wilkinson Building, Keble Road, Oxford, OX1 3RH, UK
    \and Astrophysics Research Centre, School of Mathematics and Physics, Queen's University Belfast, Belfast BT7 1NN, UK
    \and Department of Physics, University of Warwick, Gibbet Hill Road, Coventry CV4 7AL, UK
    \and Department of Physics and Astronomy, Northwestern University, 2145 Sheridan Rd, Evanston, IL 60208, USA
    \and Center for Interdisciplinary Exploration and Research in Astrophysics (CIERA), Northwestern University, 1800 Sherman Ave, Evanston, IL 60201, USA
    \and NSF-Simons AI Institute for the Sky (SkAI), 172 E. Chestnut St., Chicago, IL 60611, USA
    \and European Southern Observatory, Alonso de Córdova 3107, Vitacura, Casilla 19001, Santiago, Chile
    \and Instituto de Astrof\'isica, Pontificia Universidad Cat\'olica de Chile, Av. Vicu\~na Mackenna 4860, Santiago, Chile
    \and School of Physics and Astronomy, University of Southampton, Southampton, SO17 1BJ, UK
    \and Institute for Astronomy, University of Hawaii, 2680 Woodlawn Drive, Honolulu, HI 96822, USA
    \and DTU Space, Technical University of Denmark, Elektrovej 327--328, 2800 Lyngby, Denmark
    \and South African Astronomical Observatory, Cape Town, 7925, South Africa
    \and Department of Physics, Stellenbosch University, Stellenbosch, 7602, South Africa
    \and Institute of Space Sciences (ICE-CSIC), Campus UAB, Carrer de Can Magrans, s/n, E-08193 Barcelona, Spain
    \and Institut d'Estudis Espacials de Catalunya (IEEC), 08860 Castelldefels (Barcelona), Spain
    \and Universidad Finis Terrae, Av. Pedro de Valdivia, Providencia, Santiago, Chile
    \and Lawrence Berkeley National Laboratory, 1 Cyclotron Road MS 50B-4206, Berkeley, CA 94720, USA
    \and Department of Physics, University of California, Berkeley, CA 94720, USA
    \and Cahill Center for Astrophysics, California Institute of Technology, MC 249-17, 1216 E California Boulevard, Pasadena, CA, 91125, USA
    \and Astrophysics Research Cluster, School of Mathematical and Physical Sciences, University of Sheffield, Sheffield, S3 7RH, UK
    \and Institute for Astronomy, University of Hawai'i, 640 N. A'ohoku Pl., Hilo, HI 96720, USA
    \and Department of Astronomy, University of California, Berkeley, 501 Campbell Hall, Berkeley, CA 94720, USA
    \and Department of Physics and Astronomy, Johns Hopkins University, Baltimore, MD 21218, USA
    \and MIT Kavli Institute for Astrophysics and Space Research, Massachusetts Institute of Technology, 70 Vassar St, Cambridge, MA 02139, USA
    \and Instituto de Alta Investigaci\'on, Universidad de Tarapac\'a, Casilla 7D, Arica, Chile
    \and Universidad Andrés Bello, Facultad de Ciencias Exactas, Departamento de Física, Instituto de Astrofísica, Fernández Concha 700, Las Condes, Santiago RM, Chile
    \and CENTRA, Instituto Superior Técnico, Universidade de Lisboa, Av. Rovisco Pais 1, 1049-001 Lisboa, Portugal
    \and Research School of Astronomy and Astrophysics, Australian National University, Mount Stromlo Observatory, Cotter Road, Weston Creek, ACT 2611, Australia
    \and Centre for Gravitational Astrophysics, Research School of Astronomy and Astrophysics, Australian National University, Canberra, ACT 2601, Australia
    \and Instituto de Astrof\'isica de Canarias (IAC), E-38205 La Laguna, Tenerife, Spain
    \and Departamento de Astrof\'isica, Universidad de La Laguna (ULL), E-38206 La Laguna, Tenerife, Spain
    \and Light Bridges, Observatorio Astron\'omico del Teide. Carretera del Observatorio del Teide, s/n, G\"u\'imar, Tenerife, Spain
    \and The Oskar Klein Centre, Department of Astronomy, AlbaNova, SE-106 91 Stockholm, Sweden
}
   \date{Received December 08, 2026}

  \abstract{
  Type Ia supernovae (SNe Ia) are considered to be excellent standardisable candles, used extensively in cosmology as distance indicators and believed to originate from the thermonuclear explosion of a white dwarf. The progenitor system and explosion mechanism for SNe Ia are not well understood. We present early photometric and spectroscopic observations of the nearby SN 2026ahvu at $\sim$1 and 2.25 d from first light, respectively. High-cadence observations constrain the time of first light to a formal statistical precision of approximately one hour under our adopted power-law model, yielding a rest-frame rise time of \absphase{\tfl}$ \pm 0.09$\,d.
   The early light-curve evolution does not show any evidence for excess flux. We find negligible dust extinction contribution from the host galaxy in the line of sight of the SN. Optical \CII\ features, with initial velocities below that of \SiII\ 6355 \AA, are visible from the first spectrum (+2.25 d relative to first light) with signatures persisting until approximately six days before maximum light. They cannot be easily explained by the preliminary spectral modelling presented.  We also study the discrepancy found between different distance estimates to NGC~1433, strongly disfavouring the smallest distance of 9.1$\pm$1.0 Mpc. Overall, we find that the photometric, spectroscopic and host-galaxy properties of SN 2026ahvu are consistent with those of normal SNe Ia. SN 2026ahvu provides one of the earliest and best-sampled nearby SN Ia datasets. 
  }


   \maketitle

\nolinenumbers

\section{Introduction}

Type Ia supernovae (SNe Ia) are thought to originate from the thermonuclear explosion of white dwarfs (WDs) in a binary system (see e.g. \citealt{liu2023} for a recent review). The companion star properties and the explosion mechanism behind the WD explosion have long been under debate, with explosion models both at the Chandrasekhar mass and those at sub-Chandrasekhar masses. A popular Chandrasekhar mass explosion model is the delayed detonation model, which results from accretion onto the WD causing a runaway thermonuclear reaction  \citep{Khokhlov1991,Blondin2013,Pakmor2024}. In this model, a subsonic deflagration allows a pre-expansion of the ejecta to lower densities, before a detonation occurs. The generally favoured of the sub-Chandrasekhar mass explosion models is the `double detonation' scenario \citep{Nomoto1982,Bildsten2007,Shen2014}. This assumes an initial detonation is ignited in a layer of helium on the surface of the WD, which then ignites a secondary carbon detonation in the core of the WD. Since the first models, the mass of helium required to result in a detonation has decreased and recent models with low-He shell masses ($\sim$0.01 \msun) show good agreement with peak luminosity and spectral features of observed SNe Ia, as well as suggesting that almost all CO WD can result in double-detonation explosions \citep{townsley2019, Shen2024,boos2025}. 

The earliest observations of SNe Ia, particularly within the first few hours to days after explosion, provide a unique opportunity to investigate the physical conditions of the progenitor system and the explosion mechanism. During this phase, the observed emission is strongly influenced by the properties of the outermost ejecta, before the light curve becomes predominantly powered by the radioactive decay of $^{56}$Ni from the inner ejecta. In particular, deviations from the expected early rise, such as an excess of ultraviolet (UV) or blue emission, can provide evidence of additional energy sources. These include the interaction between the expanding ejecta and a non-degenerate companion star (e.g.~\citealt{Kasen2010, Magee2022}), or the presence of circumstellar material surrounding the progenitor system (e.g. \citealt{Goobar2015,Piro2016}). Alternatively, an early excess may arise from the presence of radioactive material near the surface of the ejecta, as would be produced in the He-shell detonation in the double-detonation explosion model (e.g.~\citealt{Kromer2010, Fink2010, Polin2019,Magee2021}). Constraining the time of explosion and the subsequent rise of the light curve can also provide constraints on the radius of the progenitor \citep{Nugent2011,Piro2013}.

Spectra obtained within the first few days after explosion help constrain the burning history and explosion physics. Signatures of unburned carbon and oxygen can be compared to explosion model predictions  (e.g.~\citealt{Mazzali2001, Blondin2013, Hosseinzadeh2023}), while the presence of He-burning products in the outer ejecta could provide evidence in favour of double-detonation scenarios \citep[e.g.][]{Jiang2017b, Liu2023b, Ni2023}. Recent observational efforts have demonstrated the potential of combining very early photometric and spectroscopic observations to investigate these signatures and place constraints on the diversity of SN Ia progenitor systems and explosion mechanisms (e.g.~\citealt{Galbany2025, Hoogendam2025, Iskandar2025, Ni2025}). Nevertheless, obtaining such observations remains challenging, and systematic studies of young SNe Ia are essential to establish the frequency and diversity of the different early-time signatures that provide constraints on the explosion mechanism.

The number of very nearby SNe Ia for which very high cadence high signal-to-noise ratio (S/N) data can be obtained is limited by the rate of SNe Ia in the local Universe. High S/N spectral time series are vital for making templates for survey detection and rates estimates, as well as for comparison to spectral modelling. In particular, normal SNe Ia that do not suffer from host galaxy extinction are important for these uses. SNe Ia in very nearby galaxies ($\lesssim$ 30 Mpc) can also be used to compare independent distance estimates - planetary nebula luminosity function distance (PNLF) can be estimated up to $\sim$20 Mpc \citep{Scheuermann2022} with Tip of the Red Giant Branch (TRGB) measurements out to distances of 28 Mpc with the \textit{James Webb Space Telescope} \citep[\textit{JWST};][]{Li2024}. 

The bulk of SNe Ia showcase a homogeneous set of observable properties that can be standardised to use as distance indicators. This is seen through well known correlations in their peak absolute magnitude and their intrinsic colour and stretch \citep{phillips1993, Tripp1998, phillips1999}. By constraining the progenitor and explosion scenario we can mitigate systematics affecting cosmological measurements. Another important source of systematic uncertainty, however, arises from dust extinction, which affects the observed luminosities of SNe Ia and may follow different extinction laws across their host galaxies \citep[e.g.][]{Gonzalez-Gaitan2021, Brout2021}.

The host-galaxy environment also provides important clues to the progenitor systems and explosion physics of SNe Ia. Properties such as stellar mass, age, metallicity, and star-formation rate can trace differences in progenitor populations and potentially influence the intrinsic luminosities, colours, and dust extinction of SNe Ia \citep[e.g.][]{Maoz2014, Anderson2015}. The environmental dependence, both locally at the SN position and across the entire galaxy, is particularly important for cosmology as well. The standardised SN Ia luminosities exhibit correlations with host-galaxy properties, such as the stellar mass, metallicity, and star formation rate \cite[e.g.][]{Kelly2010, Lampeitl2010, Sullivan2010, Childress2013, Rigault2020, Kelsey2021, Wiseman2022}. Understanding these correlations and their physical origin is essential to improving SN Ia standardisation and reducing systematic uncertainties for cosmology.

In this paper we report the discovery, as well as the early photometric and spectroscopic observations of SN 2026ahvu. In Section \ref{sec:observations}, the discovery and observations are presented. In Section \ref{sec:photometric_properties}, the light-curve properties are derived and analysed. In Section \ref{sec:spec_prop}, the evolution of the spectra is analysed and compared against literature objects. In Section \ref{sec:host}, the distance to the host galaxy is discussed and the host environment of SN 2026ahvu is analysed. In Section \ref{sec:comp_sims}, the spectra are compared to model synthetic spectra. In Section \ref{sec:discussion} our results are discussed and we conclude in Section \ref{sec:conclusion}.

\section{Discovery and observations}
\label{sec:observations}

We discovered SN 2026ahvu with the Asteroid Terrestrial-impact Last Alert System \citep[ATLAS;][]{Tonry_2018}, as part of the all-sky search for transients \citep{Smith2020}, at 17.06$\pm$0.13 mag in the ATLAS cyan (\textit{c}) band on 02 November 2026 at 04:20:36.672 UT, Modified Julian Date (MJD) 61346.181 \citep{2026TNSTR4409....1T,2026TNSAN.310....1L}.
The source was flagged autonomously by the ATLAS Virtual Research Assistant \citep{Stevance_2025}, and sent to our "fast-track" queue due to its high score and association with a galaxy at a distance $D\leq100$\,Mpc \citep{Srivastav2026}. 
The last ATLAS non-detection (5$\sigma$ unforced) was $o>18.61$\,mag in the ATLAS orange (\textit{o}) band from MJD 61345.406.  It was independently detected by GOTO \citep{GOTO_2022} just over one day later on 03 November 2026 13:04:22 (MJD 61347.543) in their \textit{L} band at 15.99$\pm0.01$ mag, with an initially released GOTO \textit{L} band 5$\sigma$ non-detection of $L>20.5$\,mag from MJD 61345.539. The non-detection on this epoch was updated to a three-sigma detection using a smaller aperture \citep{2026TNSAN.312....1O}. In Section \ref{sec:phot}, we discuss the values used in our analysis.

\begin{figure}
  \includegraphics[width=\columnwidth]{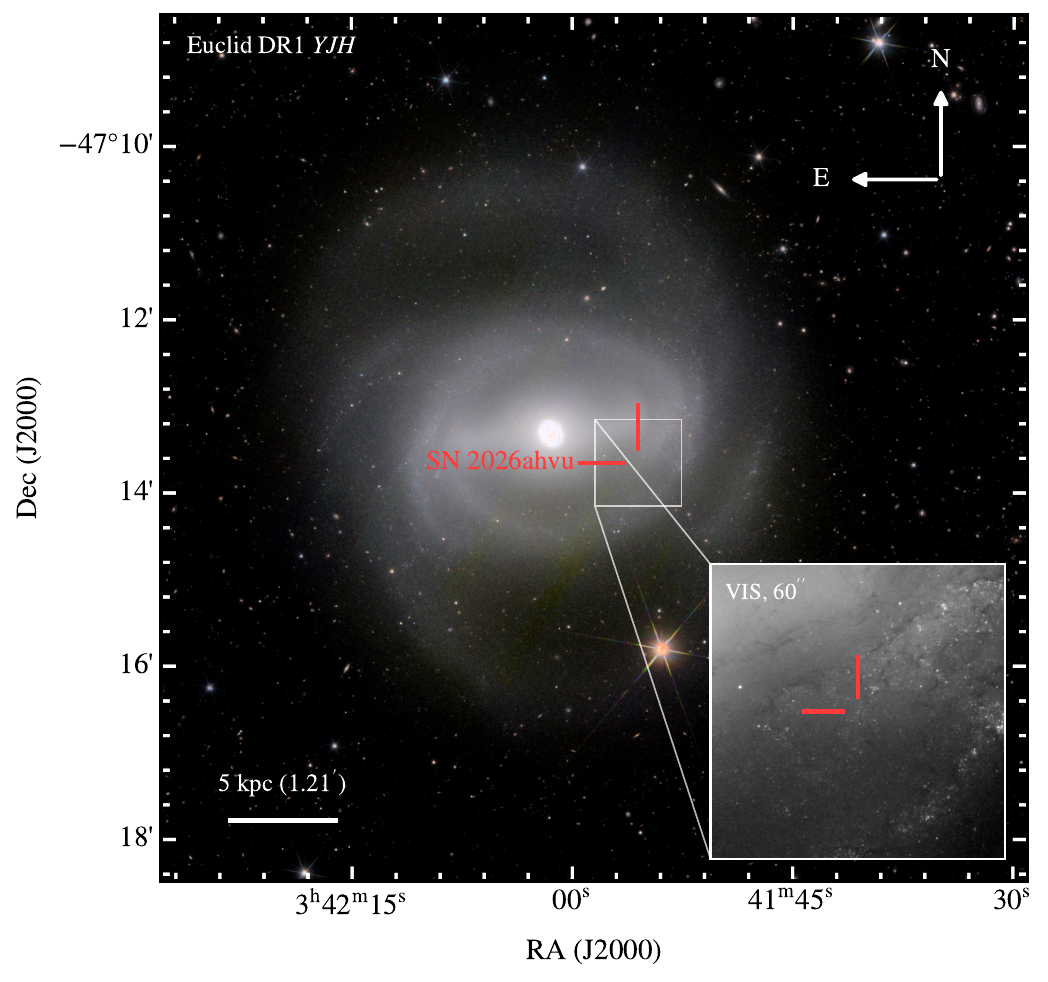}
  \caption{Euclid data release 1 \protect{\citep{Euclid2026}} composite \textit{YJH} image (VIS for the inset) of NGC~1433 and the location of SN 2026ahvu.}
  \label{fig:host}
\end{figure}

The transient was located at J2000 coordinates $\alpha = 03^{\rm h}41^{\rm m}55^{\rm s}.511,\ 
\delta = -47^\circ13'39''.39$, residing in the galaxy NGC~1433 with a redshift of $z=$\;\zred\ (Fig.~\ref{fig:host}). The transient was classified spectroscopically about a day after discovery as a young SN Ia and initially reported to be at about 9 Mpc \citep{2026TNSAN.311....1J}. See Section~\ref{sec:host} for a discussion regarding our distance estimates to the host galaxy.

\subsection{Photometry}
\label{sec:phot}

SN 2026ahvu was observed with several telescopes and instruments, which we use to create a multi-band optical light curve. 
The ATLAS \textit{co}-band light curves were obtained from the ATLAS forced photometry server\footnote{\url{https://fallingstar-data.com/forcedphot/}} \citep{Smith2020,Shingles2021}, using the transient position listed in Section \ref{sec:observations}. ATLAS scheduled special exposures of 5\,sec duration of the target, to avoid saturation or non-linearity around peak\footnote{Only the 5\,sec exposures from ATLAS after MJD=61356 are included, and the 30\, sec exposures are rejected.}. 
The GOTO \textit{L}-band photometry was obtained from the GOTO forced photometry service \citep{jarvis2026}, using corrected-aperture photometry as described in \citet{lyman2026}. As discussed in \cite{2026TNSAN.312....1O}, the latest GOTO non-detection (quoted at 5$\sigma$ level) released on the Transient Name Server (TNS)\footnote{https://www.wis-tns.org/} was updated to be a 3$\sigma$ detection with $m_L = 21.51\pm 0.37$\,mag at MJD 61345.540, using forced photometry fixed at the position of the SN. This measurement was obtained using a smaller aperture than automatically determined by the GOTO pipeline to minimise background contamination for the marginal detection. For statistical consistency and to avoid hand-tuned significances, we opt to analyse the nominal-aperture photometry from GOTO throughout our analyses.

Photometry was obtained in the \textit{giz} bands with the La Silla Schmidt Southern Survey (LS4) camera on the ESO 1.0 m Schmidt telescope at La Silla \citep[][]{Miller2025}. They consist of 5 s exposures in a dithered pattern that placed the SN on many different detectors. The images were processed with the \textsc{SeeChange} pipeline\footnote{ https://github.com/c3-time-domain/SeeChange}, which performs overscan, bias and flat-field correction and builds weight maps and bad-pixel masks for each detector (Lin et al. {\em in prep.}). It also derives the astrometric solution against Gaia DR3 and models the spatially varying point-spread function (PSF) with PSFEx\footnote{https://www.astromatic.net/software/psfex/}. 

LS4 photometry was measured with \textsc{scenic}, a forward-modelling scene-photometry code that fits all epochs in a band at once rather than relying on image subtraction  (Lin et al. {\em in prep.}). The model has two parts: (i) a static component, with field stars from Gaia Data Release 3 \citep[DR3;][]{Gaia2023} and Legacy Survey Data Release 10 \citep[DR10;][]{Arjun2019}, with the host galaxy NGC 1433 represented by a 41 $\times$ 41 grid of fixed-sky-position components spaced 1.5$\arcsec$ apart, and (ii) a variable point source at the SN position. Each epoch is rendered through its own astrometric solution and SeeChange PSF. A deep Dark Energy Survey DECam image \citep{DECam2015} serves as a SN-free reference epoch that constrains the host model and fixes the flux scale. Per-epoch zero points come from PSF photometry of Gaia DR3 stars, converted to the Legacy Survey DR10 AB system. Small per-epoch photometric scale factors are then self-calibrated in the joint fit.  Measurements from the same night were combined into per-visit means, with outlier rejection. Their uncertainties combine the frame-to-frame scatter, which is dominated by detector-to-detector zero-point differences, with the statistical errors. The resulting magnitudes are on the AB system in the LS4 natural \textit{giz} bandpasses. 

All photometry was corrected for Milky Way (MW) extinction of $E(B-V) = 0.0077 \pm 0.0003$ mag \citep{Schlafly_2011}, using the extinction law of \citet{1999PASP..111...63F}. No \textit{K}-corrections were applied given the very low redshift of the SN.

\subsection{Spectroscopy}

Table \ref{table:spec_log} lists the spectroscopic observations of SN 2026ahvu.
At \phasetfl{61347.41} d after the estimated first light time (see Section \ref{sec:early_lc}), we obtained the first spectrum using the DEep Imaging Multi-Object
Spectrograph \citep[DEIMOS;][]{DEIMOS_2003} on the Keck II 10\,m telescope, which led to the SN Ia classification \citep{2026TNSAN.311....1J}. We updated the quick-look version available on the TNS with a re-extracted spectrum using the \texttt{PypeIt} package \citep{pypeit:joss_pub}, which improves the calibration in the blue. 
The source was autonomously queued for spectroscopy with the Mookodi instrument on the Lesedi telescope at South African
Astronomical Observatory (SAAO), as part of our ongoing automatic follow-up programmes. The Virtual Research Assistant \citep{Stevance_2025}
recognised the target as being of interest and observations were queued server side with the ATLAS API Client \citep{2026JOSS...11.9462S} and the {$\tt atlas\_sao$} pipelines \citep{stevance_2026_24686897}, before being triggered by the SAAO Intelligent Observatory Framework \citep{2024JATIS..10b5005E, 2025RMxAC..59..201E}.

Public optical spectra obtained by the Public AEON Spectroscopic Survey for Transient Astronomy (PASSTA) collaboration\footnote{https://astro-passta.github.io/} \citep{2025PASSTA} were downloaded from WISeREP\footnote{https://www.wiserep.org} \citep{2012PASP..124..668Y}. The spectra were obtained at the Southern Astrophysical Research Telescope (SOAR), Cerro Pachón, Chile, with the Goodman spectrograph \citep{2004SPIE.5492..331C} as part of NOIRLab Survey Program 2025B-886282 (PI: G.~Hosseinzadeh). These data were supplemented with additional SOAR/Goodman observations (NOIRLab program SOAR2026B-007; PI N.~Rehemtulla) using the 400M1 and 400M2 gratings on 07 and 23 November 2026, which were reduced with standard procedures implemented in \texttt{PypeIt}. The DEIMOS, Mookodi, and Goodman spectra were corrected for tellurics using a scaled atmospheric model.

Several spectra were obtained using
ESO Faint Object Spectrograph and Camera version 2 \citep[EFOSC2;][]{Buzzoni1984} mounted on the 3.58-m ESO New Technology Telescope (NTT), La Silla, Chile, as part of the extended Public ESO Spectroscopic Survey for Transient Objects collaboration \citep[ePESSTO+;][]{Smartt2015}. These spectra were reduced using the ePESSTO+ pipeline, including telluric corrections. The EFOSC2 Grism 11 covers the wavelength range 3380\,-\,7520 $\AA$ and Grism 16 covers 6015\,-\,10320 $\AA$. Spectra taken with these grisms on the same night were stitched together using \texttt{specutils}. The first EFOSC2 spectrum at \phasetfl{61348.26} d post first light was obtained with Grism 13 covering the wavelength range 3685\,-\,9315 $\AA$. All spectra were corrected for MW extinction with the value from Section \ref{sec:phot}.

\begin{table}
\caption{Spectroscopic observations of SN 2026ahvu. }
\label{table:spec_log}      
\centering      
\tiny
\begin{tabular}{l c c c c c}          
\hline\hline                        
UT & MJD & Time since &Phase   &Telescope+  \\    
 (2026) &     &  $t_{\rm fl}$  (d) & (d)   &        Instrument  \\
\hline                                  
    11-03 09:48:52 & 61347.41 &\phasetfl{61347.41}& \phase{61347.41} & Keck2+ DEIMOS \\      
    11-03 20:11:16 & 61347.84 &\phasetfl{61347.84}& \phase{61347.84} & Lesedi+Mookodi \\
    11-04 06:14:24 & 61348.26 &\phasetfl{61348.26} & \phase{61348.26} & NTT+EFOSC2 \\
    11-05 04:02:30 & 61349.17 &\phasetfl{61349.17} & \phase{61349.17} & SOAR+Goodman \\ 
    11-06 04:55:44 & 61350.21 &\phasetfl{61350.21}& \phase{61350.21} & SOAR+Goodman \\
    11-07 04:48:00 & 61351.20 &\phasetfl{61351.20}& \phase{61351.20} & SOAR+Goodman \\ 
    11-09 02:09:36 & 61353.09 &\phasetfl{61353.09}& \phase{61353.09} & NTT+EFOSC2 \\
    11-11 04:48:00 & 61355.20 &\phasetfl{61355.20}& \phase{61355.20} & NTT+EFOSC2 \\
    11-13 07:26:24 & 61357.31 &\phasetfl{61357.31}& \phase{61357.31} & NTT+EFOSC2 \\
    11-22 05:02:24 & 61366.21 &\phasetfl{61366.21}& \phase{61366.21} & NTT+EFOSC2 \\
    11-23 06:28:48 & 61367.27 &\phasetfl{61367.27}& \phase{61367.27} & SOAR+Goodman \\
    11-25 03:21:36 & 61369.14 &\phasetfl{61369.14}& \phase{61369.14} & NTT+EFOSC2 \\
    11-27 05:45:36 & 61371.24 &\phasetfl{61371.24}& \phase{61371.24} & NTT+EFOSC2 \\
\hline
\end{tabular}
\end{table}

\section{Photometric properties}
\label{sec:photometric_properties}

\subsection{Optical light curves and SALT3 fits}
\label{sec:light_curve}

\begin{figure}
  \includegraphics[width=\columnwidth]{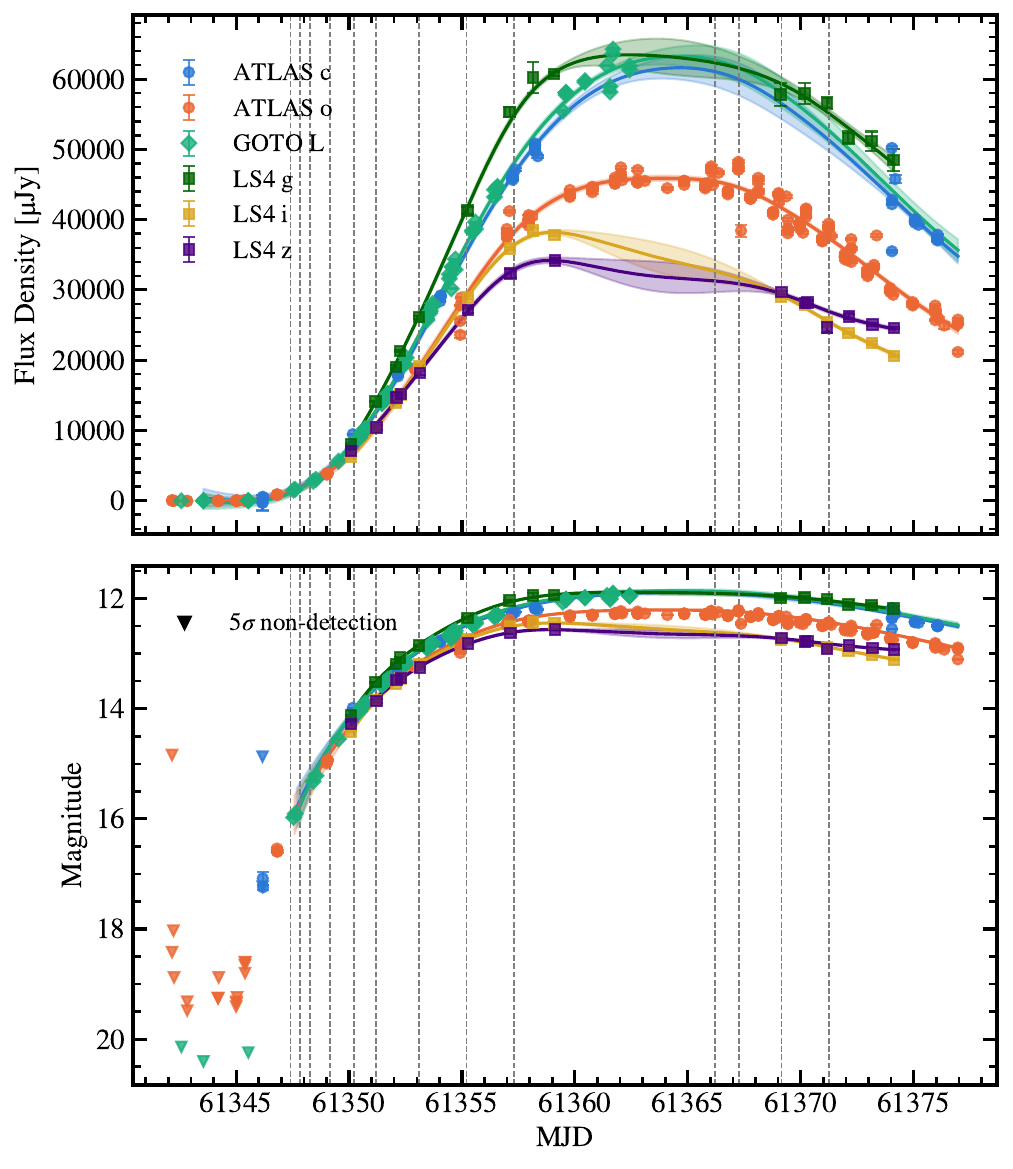}
  \caption{ATLAS \textit{co}, GOTO \textit{L} and LS4 \textit{giz} band flux light curves fit using a GP model (top panel). Dashed vertical lines indicate the epochs of spectroscopic observations obtained for this work. The magnitude representation of the GP fit (bottom panel) is truncated at a S/N of three for visualisation purposes.}
  \label{fig:gp_fit}
\end{figure}

Figure \ref{fig:gp_fit} shows the optical light curves of SN 2026ahvu obtained in the ATLAS \textit{co}, LS4 \textit{giz}, and GOTO \textit{L} bands, including pre-discovery points. The spectral epochs are marked on the plot.  The light curves were interpolated in time and wavelength using a Gaussian process (GP) regression model, implemented using \texttt{GEORGE} \citep{ambikasaran2016} which is also shown in Fig.~\ref{fig:gp_fit}. The ATLAS and GOTO photometry were fitted together, while the LS4 \textit{giz} photometry was fitted independently due to overlapping wavelength coverage but shifted effective wavelengths. This can cause issues in the 2D GP fitting. The last two non-detections in the \textit{o} band and the last non-detection in the \textit{L} band were incorporated into the fits performed in flux space to provide pre-first light constraints. 

We adopt a product kernel comprising a Mat\'ern-5/2 and squared-exponential kernel for the time and wavelength dimension, respectively. An additional white-noise term is included in the model. The kernel hyper-parameters are optimised by maximising the log marginal likelihood, with the wavelength length scale fixed at 6000 \AA. GP fit measurements with a S/N below three were excluded to remove poorly constrained measurements at early phases. The fits were converted to magnitude (shown in bottom panel of Fig.~\ref{fig:gp_fit}). The uncertainties were propagated by accounting for both the individual GP prediction errors and their covariance.

\begin{figure}
  \includegraphics[width=\columnwidth]{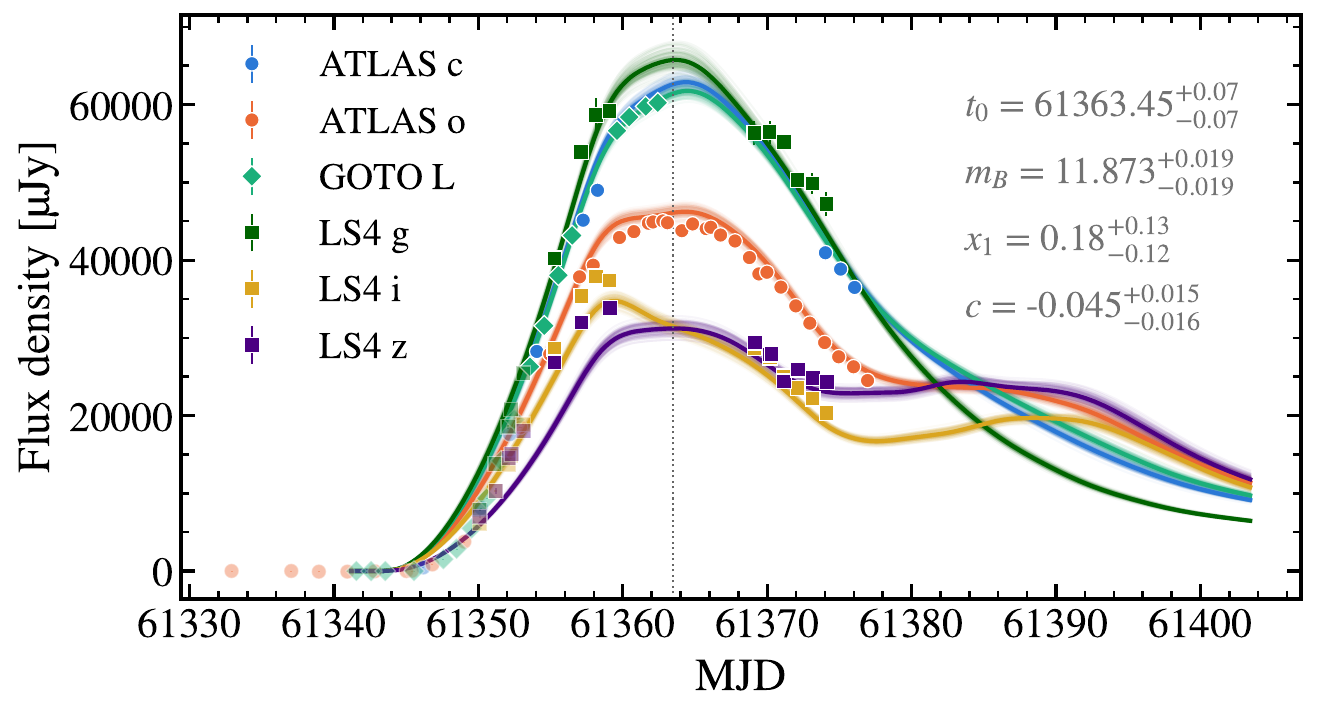}
  \caption{ATLAS \textit{co} bands, GOTO \textit{L} band, and LS4 \textit{giz} bands flux light curves of SN 2026ahvu shown as coloured points. Data before -10\,d are not included in the fit and shown with lower opacity. The median (thick lines) and 100 posterior draws (faint lines) of the SALT3 MCMC fits to the photometry are also shown. The dotted vertical line shows the time of maximum, $t_0$. The light-curve parameters are reported on the plot and in \protect{Section \ref{sec:light_curve}}, and fall well within the bulk distribution of the normal SNe Ia.}
  \label{fig:salt3_fit}
\end{figure}

The SALT3 \citep{Guy2007, Kenworthy2021} fit, within the \texttt{sncosmo} framework \citep{Barbary2016}, to the ATLAS \textit{co} bands, GOTO \textit{L} band and LS4 \textit{giz}\footnote{The LS4 filters response functions used do not include atmospheric-extinction correction.} bands data of SN 2026ahvu is shown in Fig.~\ref{fig:salt3_fit}. The ATLAS unit in Chile has a known residual offset of $0.04$\,mag 
\citep[][Murakami et al. {\em in prep.}]{Marlin2026} so we have removed the ATLAS \textit{o}-band photometry from this unit -- its \textit{c}-band is not significantly affected. Binned data using nightly weighted averages are employed. The very early light curves are not well reproduced by SALT3, because the model is poorly  constrained before $-10$ d \citep[e.g.][]{Rigault2025a}. 
Therefore, we fit only the rest-frame phases $\geq -10$ d, iterating the cut on the time of peak light, $t_0$, until convergence. 

This results in a 
$t_0 = \text{MJD}\,\tzero \pm 0.07$, 
light-curve stretch
$x_1 =$\SALTxfull, 
colour at peak
$c =$\SALTcfull, 
and peak magnitude in the \textit{B} band of
$m_{B,\rm max}=$\SALTmBfull\ mag (defined as $-2.5\text{log}_{10}(x_0) + 10.635$, where $x_0$ is an amplitude scale factor; \citealt{Guy2007, Guy2010}).
These light-curve parameters fall well within the bulk distribution of normal SNe Ia from the Zwicky Transient Facility SN Ia Data Release 2 \citep[ZTF SN Ia DR2;][]{Rigault2025} volume-limited sample \citep[e.g.][]{Ginolin2025b, Ginolin2025a}.  The measured colour suggests little to no host extinction. Alternative SALT3 fits with ATLAS and GOTO only, and with LS4 only are presented in Section \ref{app:salt3_fits_alt}. Broadly consistent values of  $t_0$, $x_1$, $c$, and $m_{B,\rm max}$ are found for the different fits.

For an ATLAS-only analysis, we also use the methods from the TITAN analysis and fit SN\,2026ahvu with SALT3  
\citep[Dovekie calibration;][]{Marlin2026,Popovic2026}, 
and the internal corrections and calibrations described in \cite{Marlin2026}, accounting for intra-chip, inter-chip and wavelength adjustments to the filters. Again we excluded the ATLAS $o-$band data from the unit in Chile. This returns 
$x_1$=\SALTx1\ and $c$=\SALTc, and $m_{B,\rm max}=$\SALTmB\,mag. 
The ATLAS survey is finalising the data release (DR1) of the Type Ia Supernova Trove from ATLAS in the Nearby Universe (TITAN) sample 
\citep[][Murakami et al. {\em in prep.}]{Marlin2026,Tweddle2026}.
The stretch of SN 2026ahvu coincides with the TITAN median $x_1$ of $z\leq0.05$ sample of $-$0.18 (16th–84th percentile range $-1.90$ to $0.83$), while its colour is slightly bluer than the median $c$ of 0.004 (16th–84th percentile range $-0.105$ to $0.135$). 
The different values from the model SALT3 fits shown here and in Section \ref{app:salt3_fits_alt} (all filters, only ATLAS with updated calibrations, LS4 only, ATLAS \textit{co} and GOTO \textit{L} only) highlight the homogeneity required in employing calibrations for precision photometry. 

\subsection{Early light curves}
\label{sec:early_lc}
\begin{figure}
  \includegraphics[width=\columnwidth]{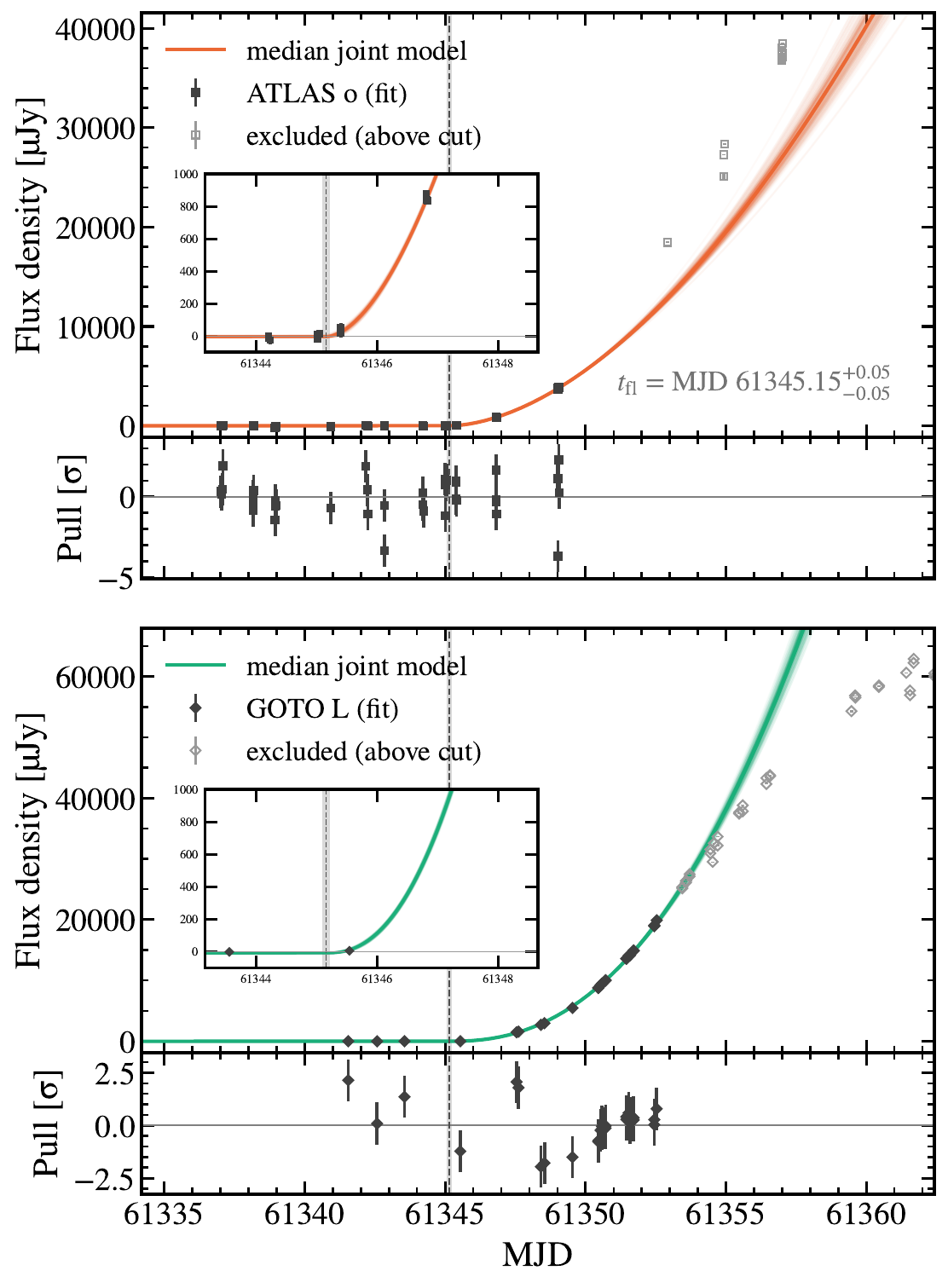}
  \caption{Power-law fit to the rise time of SN 2026ahvu, following the methodology from \protect{\cite{Miller2020}}. Data up to $40\%$ of peak flux is included (black symbols). A common time of first light is assumed for both bands, but the rest of the parameters are independent for each. The residuals in units of uncertainty include $1\sigma$ vertical bars for visual guidance.}
  \label{fig:lc_rise}
\end{figure}

To constrain the time of first light, $t_{\rm fl}$, and the rise of the light curve, a power-law model was jointly fit, following the approach from \cite{Miller2020}, to the early-time \textit{o} and \textit{L} band light curves. The ATLAS \textit{c} band is excluded due to insufficient coverage and the LS4 coverage starts later. Different parameters are assumed per band, except for $t_{\rm fl}$ for which we assume a common value. The fits to the early light curves are shown in Fig.~\ref{fig:lc_rise}. For our fiducial case, we use data up to $40\%$ of peak flux\footnote{Here we use the SALT3 fit $x_0$ value (Sect.~\ref{sec:light_curve}) as a single peak flux used for all bands.} similar to \cite{Miller2020} , which is $<\text{MJD}\,61350$ for ATLAS $o$ and $<\text{MJD}\,61353$ for GOTO $L$. The fit gives $t_{\rm fl} = \tfl \pm 0.05$\,MJD. The GOTO $L$ band follows a power rise until $\sim$9 d after $t_{\rm fl}$, with an index of $\alpha_L = 2.33 \pm 0.04$. The redder ATLAS $o$ band, with index $\alpha_o = 1.76 \pm 0.04$, already deviates at 8 d after $t_{\rm fl}$. Including the subsequent ATLAS epoch (${\sim}\text{MJD}\,61353$) shifts $t_{\rm fl}$ to MJD $61343.88^{+0.06}_{-0.07}$ (${\sim}1.3$\,d earlier) and increases the fit residuals and power-law indices across the bands to values of around three, which are likely too steep for a typical SN Ia \citep{Miller2020, Liu2026}. If only data $< \text{MJD}\,61350$ are used instead for both bands, $t_{\rm fl}$ shifts by $+0.09$\,d with respect to our fiducial case and with a relatively small effect on the power-law indices but returns larger uncertainties on all parameters.

The photospheric velocity ($v_{\rm ph}$) evolution of \SiII\ $\lambda6355$ feature (see Section \ref{sec:spec_meas} for details on the method) was modelled relative to the time since explosion ($t_{\rm exp}$) using the decreasing power-law relation, $v_{ph}\approx A(t-t_{\rm exp})^{-0.22}$ of \citet{Piro2013}, where A is a scale factor. Including the first seven points, we calculate a $t_{\rm exp}= \rm{MJD}\ 61345.35\pm0.22$. Changing the number of points included into the fit did not have a large impact on $t_{\rm exp}$, changing it by $\sim$0.4 d. The calculated $t_{\rm exp}$ is consistent at the 2$\sigma$ level (although later) with the $t_{\rm fl}$ of MJD $\tfl\pm$0.05, suggesting there is no statistically significant `dark phase' between the SN explosion and the appearance of photons \citep{Piro2013}. However, the exact constraint is sensitive to the choice of data fitted. One possible explanation is the presence of sufficient $^{56}$Ni in the outer layers that there is no delay between the explosion and the emergence of optical photons. SN 2010jn, which had very high line velocities was suggested to have a dark phase of $\sim$1 d \citep{Hachinger2013}, while SN 2011fe, which has similar velocities to SN 2026ahvu (see Section \ref{SiCaevol}), was found to have a dark phase of $\sim$1.4$\pm0.5$ d \citep{Mazzali2014}, suggesting a more centrally concentrated distribution of $^{56}$Ni in SN 2010jn and SN 2011fe.

From visual inspection of the combined light curves and the power-law fit, we do not see an apparent early excess as clearly seen in some other SNe Ia \citep[e.g.][]{Cao2015, Marion2016, Jiang2017b, Hosseinzadeh2017, Dimitriadis2019, Miller2020b, Ashall2022}. However, an early flux excess is mostly expected in bluer bands, so the broad bands from ATLAS and GOTO could partially mask its presence. Moreover, although the rate of early-excess events is expected to be somewhat high \citep[${\sim}20-30\%$ of SNe Ia; e.g.][]{Deckers2022, Magee2022, MBravo2026} or potentially part of a continuum of SN Ia properties \citep{Liu2026}, these are not ubiquitous. 

Using the SALT3 $t_0$, we estimate a rest-frame rise time from $t_{\rm fl}$ to peak of \absphase{\tfl}$\pm 0.09$ d, consistent with average value measured for normal SNe Ia of ${\sim}18-19$\,d \citep{Ganeshalingam2011, GonzalezGaitan2012, Firth2015, Miller2020, Liu2026}.  The last non-detection in the ATLAS o band occurs just 0.26 d after our estimated time of first light, providing an additional constraint on the early rise of the light curve.

\begin{figure}
  \includegraphics[width=\columnwidth]{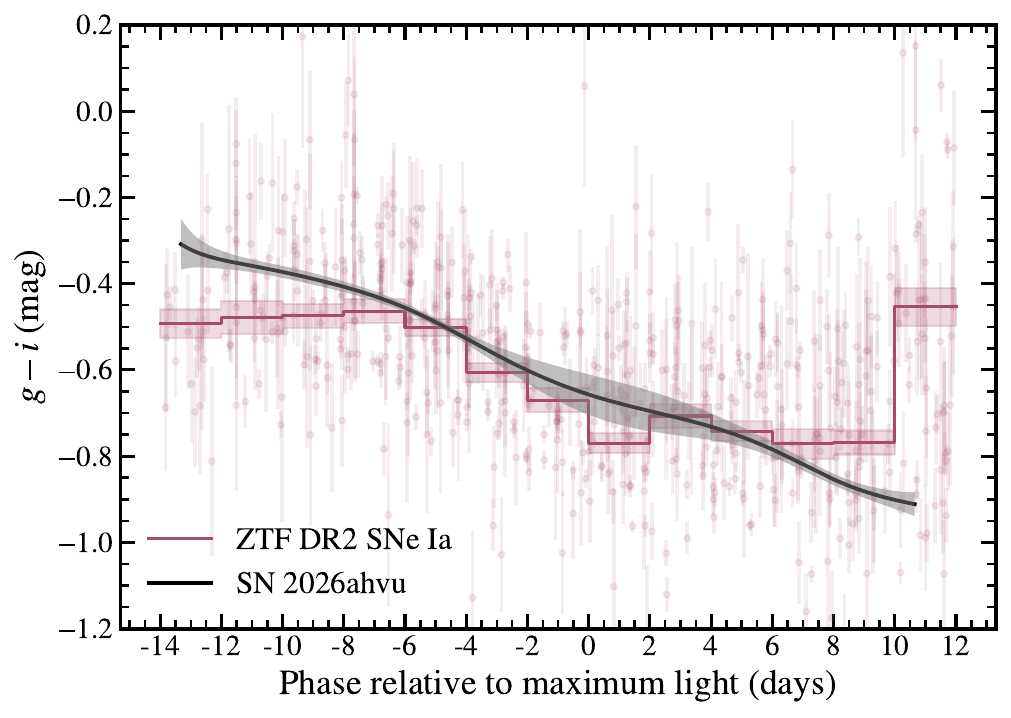}
  \caption{The SN 2026ahvu LS4 \textit{g}$-$\textit{i} colour curve shown as a solid black line with the one-sigma uncertainty region shown as the shaded region. The \textit{g}$-$\textit{i} colour measurements from the ZTF DR2 SNe Ia sample are shown for comparison, with the solid pink histogram indicating the weighted mean of the sample in two day phase bins and the shaded region indicating the standard error of the mean.}
  \label{fig:colour}
\end{figure}

\subsection{Colour evolution}
\label{sec:colour}

Figure \ref{fig:colour} shows the LS4 \textit{g}$-$\textit{i} colour evolution of SN 2026ahvu that was calculated by subtracting the \textit{i}-band GP fit from the \textit{g}-band GP fit on a common time grid. We also show the ZTF SN Ia DR2 \citep{Rigault2025} \textit{g}-\textit{i} colour curves of normal SNe Ia (Marcozzi et al. {\em in prep.}) for comparison.  To avoid highly host extincted SNe Ia, only objects that were far from the centre of their host galaxy were used based on a directional light radius distance \citep[d$_{\rm DLR}$;][]{Sullivan2006,Smith2012,Gupta2016} cut of $\ge$ 1.5. 

The \textit{g}$-$\textit{i} colour evolution of SN 2026ahvu agrees with that of the weighted mean ZTF DR2 SNe Ia sample (estimated in phase bins of widths of two days) until $\sim$10 d after maximum light. At the earliest times (before $-$12 d from peak), SN 2026ahvu is slightly redder than the mean of the ZTF DR2 SN Ia sample, although its colours remain within the observed diversity of normal SNe Ia. After that, its colour evolution closely follows that of the comparison sample until approximately 10 d after maximum light, after which it becomes slightly bluer. Overall, SN 2026ahvu closely follows the \textit{g}-\textit{i} colour evolution of the bulk normal SNe Ia from phases $-$14 to 10 d from peak light.

\section{Spectroscopic properties}
\label{sec:spec_prop}

\begin{figure}
\centering
\includegraphics[width=\columnwidth]{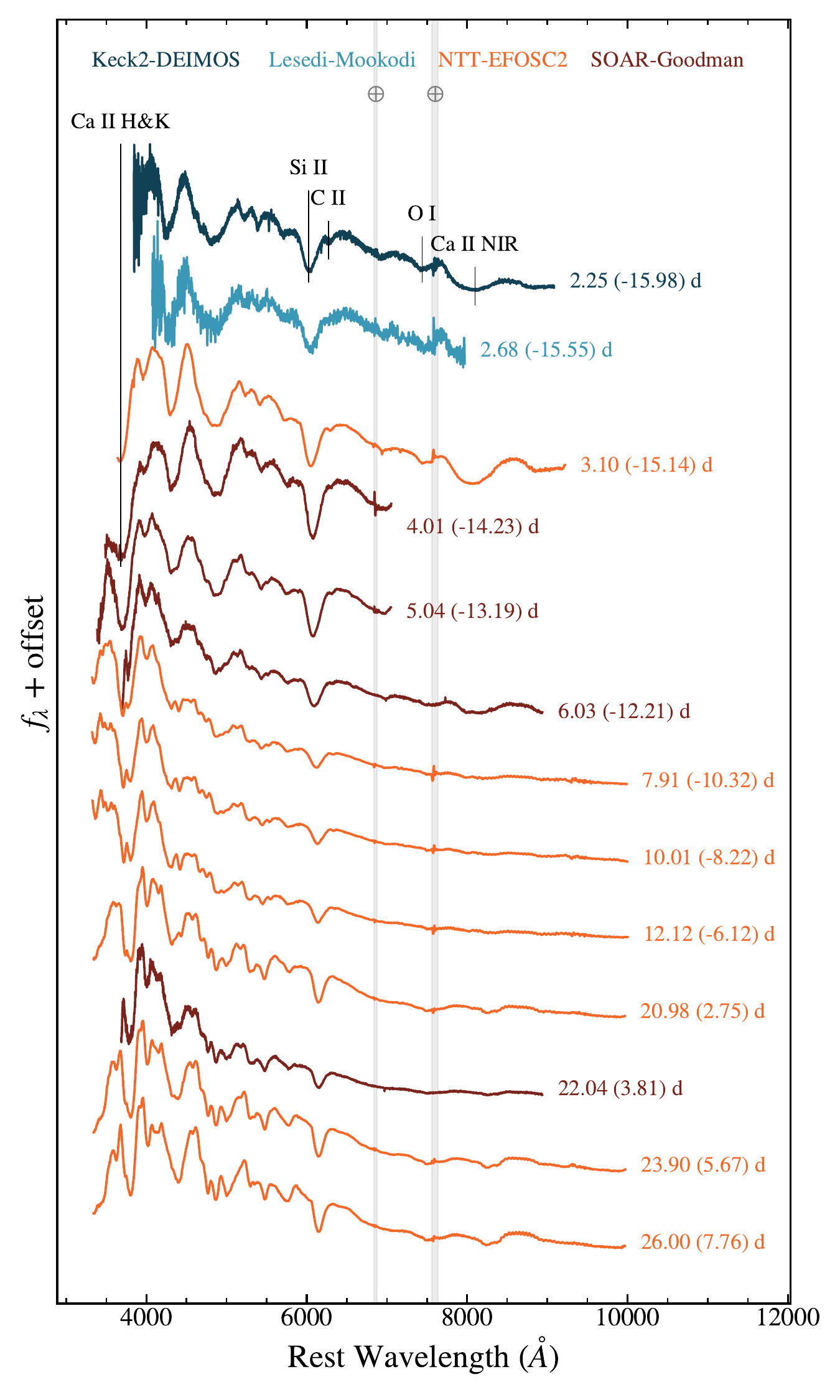}
\caption{Optical spectral evolution of SN 2026ahvu, as a function of time since $t_{\rm fl}$, with time relative to peak shown in brackets. }
\label{fig:26ahvu_spectral_evolution}
\end{figure}

The spectral evolution of SN 2026ahvu is shown in Fig.~\ref{fig:26ahvu_spectral_evolution} ranging from \phasetfl{61347.41} to \phasetfl{61371.24} d relative to time of first light (\phase{61347.41} to +\phase{61371.24} d from SALT3 peak light). Typical features of early SN Ia spectra are seen, including intermediate mass elements (\CaII, \SiII), along with \CII\ and  \OI. In Section \ref{sec:spec_meas}, we describe the fitting of \SiII, \CaII\ near-infrared (NIR) triplet, and \CII\ features, while in Section \ref{SiCaevol}, we discuss its spectral evolution. 

\subsection{Spectral measurements}
\label{sec:spec_meas}
\begin{figure}
\centering
\includegraphics[width=\columnwidth]{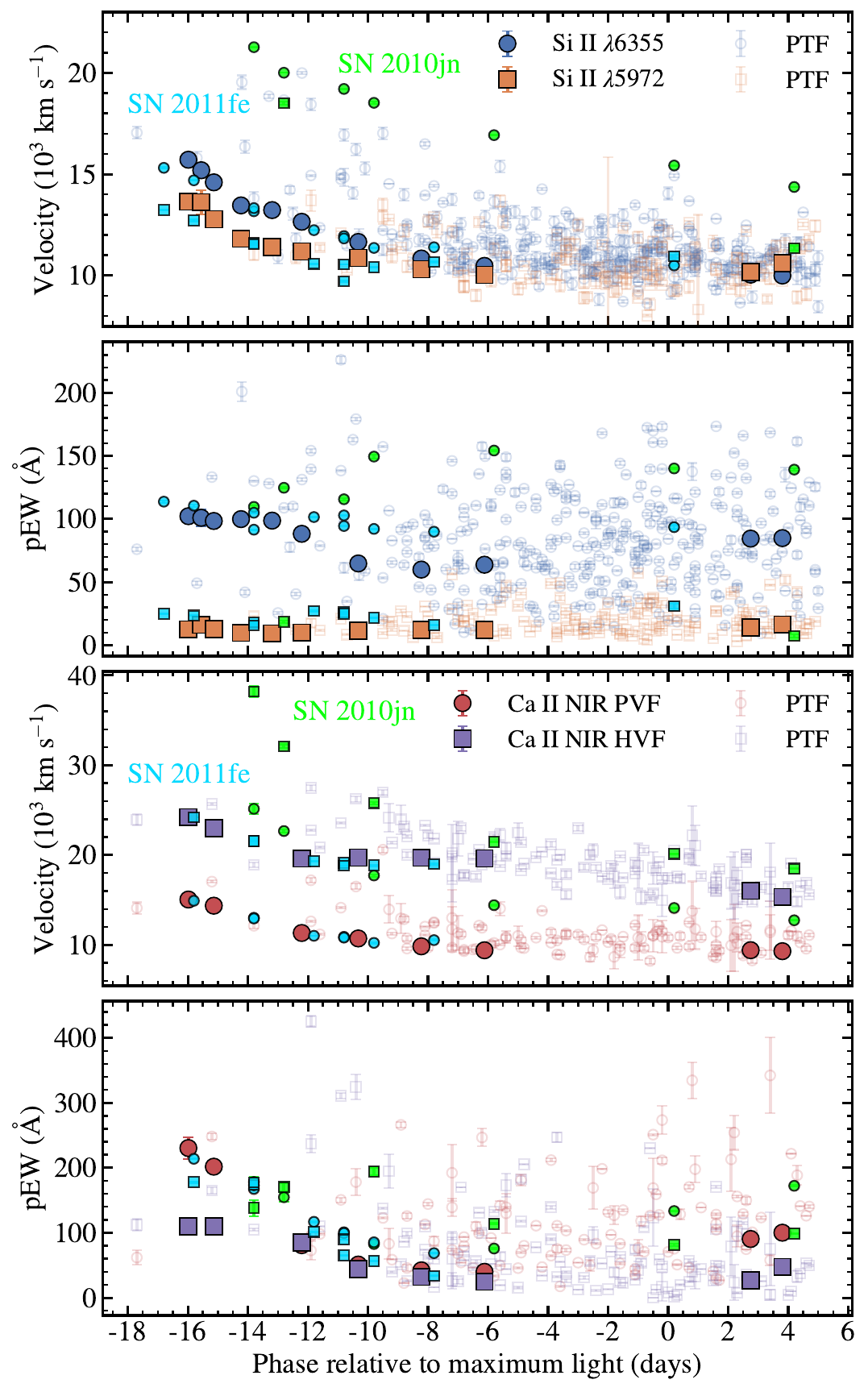}
\caption{The evolution of the velocities and pEW of the \SiII\ (top two panels)  and \CaII\ NIR (bottom two panels) absorption features. SN 2026ahvu measurements are shown with higher opacity as compared to the measurements from the PTF sample of \protect{\cite{Maguire2014}}. SN 2010jn and SN 2011fe are highlighted in neon green and neon blue, respectively.}
\label{fig:26ahvu_feature_velpew}
\end{figure}

We measured the expansion velocities and pseudo-equivalent widths (pEWs) of the \SiII\ $\lambda5972$, \SiII\ $\lambda6355$, \CII\ $\lambda6580$, and \CaII\ NIR triplet features from 2 to 26 d since first light ($-$16 to +8 d since peak light) using SiaFit\footnote{\url{https://github.com/UmutBurgaz/SiaFit}},  which uses the Gaussian fitting method described in \citet{burgaz2025a}. We first define a pseudo-continuum by selecting regions on each side of the absorption features and fitting a straight line. The spectra are normalised by this pseudo-continuum before fitting. Both \SiII\ features, as well as the \CII\ feature, are considered as doublets and the components are required to have the same velocity, width, and strength, assuming an optically thick regime. The measured expansion velocities and pEWs of the features are shown in Fig.~\ref{fig:26ahvu_feature_velpew} from $-$16 to +4 d relative to peak light.  The uncertainties were estimated using Monte Carlo realisations, varying the continuum positions and resampling the fluxes according to their estimated uncertainties. An additional 200 km s$^{-1}$ was added in quadrature to the velocity uncertainties to account for systematic uncertainties that are not captured from the Monte Carlo realisations \citep{Maguire2014,burgaz2025a}.

For the \CaII\ NIR triplet (8498, 8542, 8662 \AA), we follow the method of \citet{Maguire2014} and assume that the feature contains both photospheric-velocity (PVF) and high-velocity (HVF) components. We fit six Gaussian profiles simultaneously, three for each velocity component, with the lines in each triplet constrained to have the same velocity, width, and strength. The \CaII\ PVF velocity is restricted to within 25\% of the measured Si II $\lambda6355$ velocity, while the HVF velocity must be at least 2000 \kms\ higher than the \SiII\ velocity. We tested the impact of fitting only PVF components but found  worse fitting lines, with significantly increased residuals, suggesting that a HVF component is required. The spectrum at \phase{61366.21} d post peak also shows a clear detached HVF component. 

\begin{figure*}
\centering
\includegraphics[width=\textwidth]{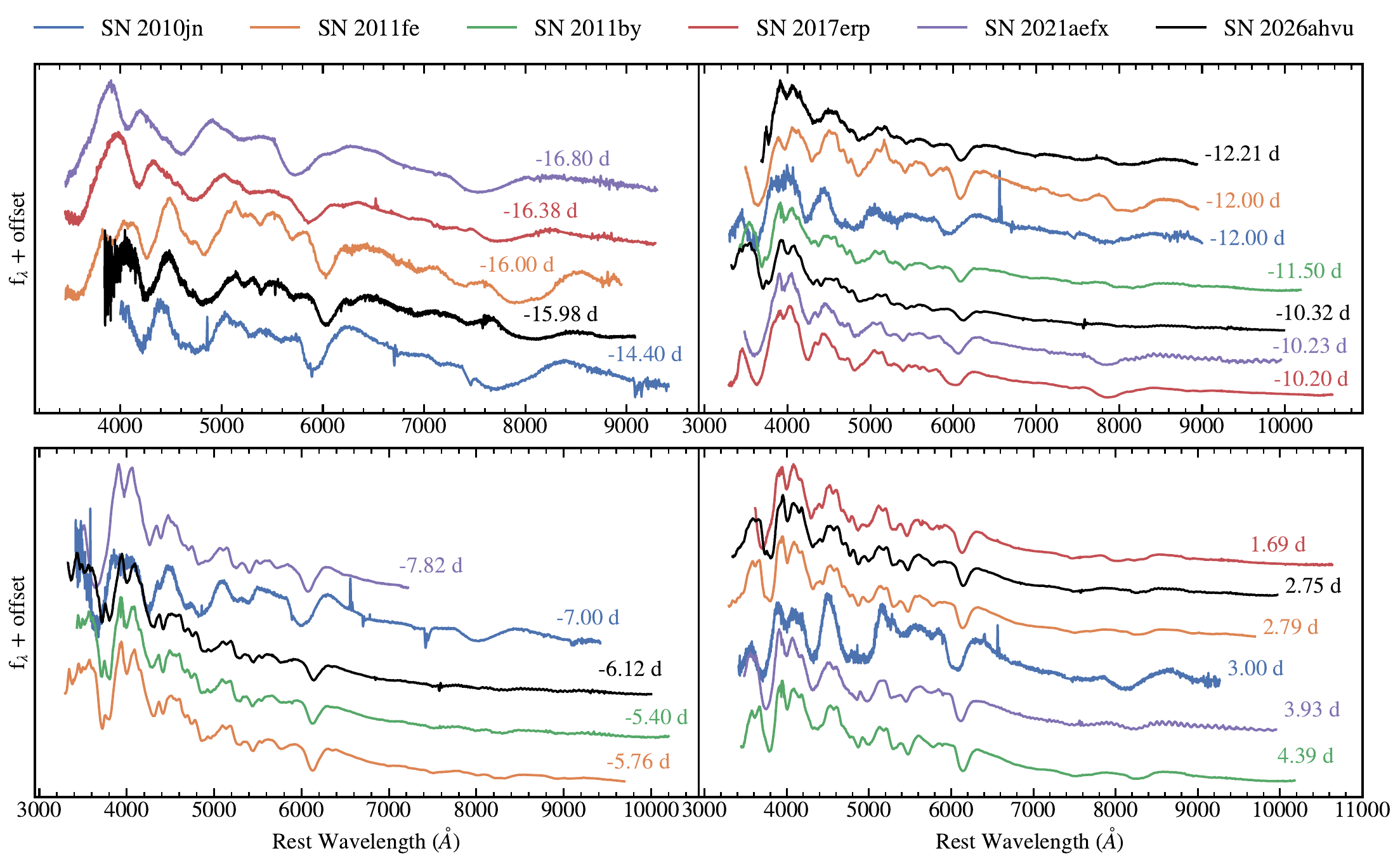}
\caption{Five spectra of SN 2026ahvu are compared to the early spectra of five SNe Ia with comparably phased spectra. All comparison spectra have been corrected for MW extinction and deredshifted.  }
\label{fig:26ahvu_spec_comparison}
\end{figure*}

\subsection{Spectroscopic evolution}
\label{SiCaevol}
The velocities and pEW of the \SiII\ and \CaII\ NIR triplet features of SN 2026ahvu from $-$16 to $+$4 d are shown in Fig.~\ref{fig:26ahvu_feature_velpew}, with the corresponding measurements listed in Table \ref{table:spectral_prop_log} and Table \ref{table:spectral_prop_log_2}. The velocities and pEW of the SN Ia sample from the Palomar Transient Factory \citep[PTF;][]{Maguire2014} are shown for context. There are only three SNe Ia in the PTF sample with spectra prior to $-$15 d: PTF10zdk, SN 2011fe/PTF11kly, and PTF11qnr. They all show early \SiII\ 5972 and 6355 \AA\ velocities that are consistent with SN 2026ahvu. At slightly later epochs ($-$14 to $-$10 d),  there are a few SNe Ia in the PTF sample that have significantly higher velocities, including SN 2010jn/PTF10ygu \citep[][]{Hachinger2013,Maguire2014}.  The \SiII\ $\lambda6355$ velocity of SN 2026ahvu decreases from 15,710 $\pm 210$ \kms\ at \phase{61347.41} d to 10,480 $\pm 210$ \kms\ at \phase{61357.31} d with respect to peak, corresponding to a decrease of $\sim$ 5,230 \kms\ over $\sim$10 d. 

In the bottom panels of Fig.~\ref{fig:26ahvu_feature_velpew}, the \CaII\ NIR velocities and pEW of SN 2026ahvu are seen to be similar to SN 2011fe and the majority of the PTF sample. Again SN 2010jn  sits well above the bulk of the PTF sample, with \CaII\ HVF component values of nearly 40,000 \kms. For SN 2026ahvu, HVF velocities range from 24,210 to 15,340 \kms, going from earliest epoch to a few days post peak. The PVF velocities range from 15,060 to 9,310 \kms\ in the same time frame. The presence of a high-velocity \CaII\ contribution at early times is expected since $\sim$95 per cent of SNe Ia with spectra before $-$5 d relative to peak requiring their presence \citep{Childress2013,Maguire2014}. Both \CaII\ components weaken before peak and then may begin to strengthen slightly after peak.

In Fig.~\ref{fig:26ahvu_spec_comparison}, five spectra of SN 2026ahvu, at \phase{61347.41}, \phase{61351.20}, \phase{61353.09}, \phase{61357.31}, and +\phase{61366.21} d relative to peak, are compared to well-observed similarly phased SN Ia spectra. In the first phase bin of before $-$14 d from peak, SN 2026ahvu is most similar in spectral line strengths and line velocities to SN 2011fe. SN 2017erp \citep{Brown2019} shows slightly lower line velocities than very high-velocity SN 2010jn, while SN 2021aefx displays the highest velocities (up to 40,000 \kms\ at the earliest times) -- SN 2021aefx was found to have a flux excess in its early light curves \citep{Hosseinzadeh2022,Ni2023}. At phases later than $-$13 d relative to peak, SN 2026ahvu is most similar in terms of velocities and main feature strengths and widths to SN 2011fe and SN 2011by \citep{Stahl2020}.

\begin{figure}
\centering
\includegraphics[width=\columnwidth]{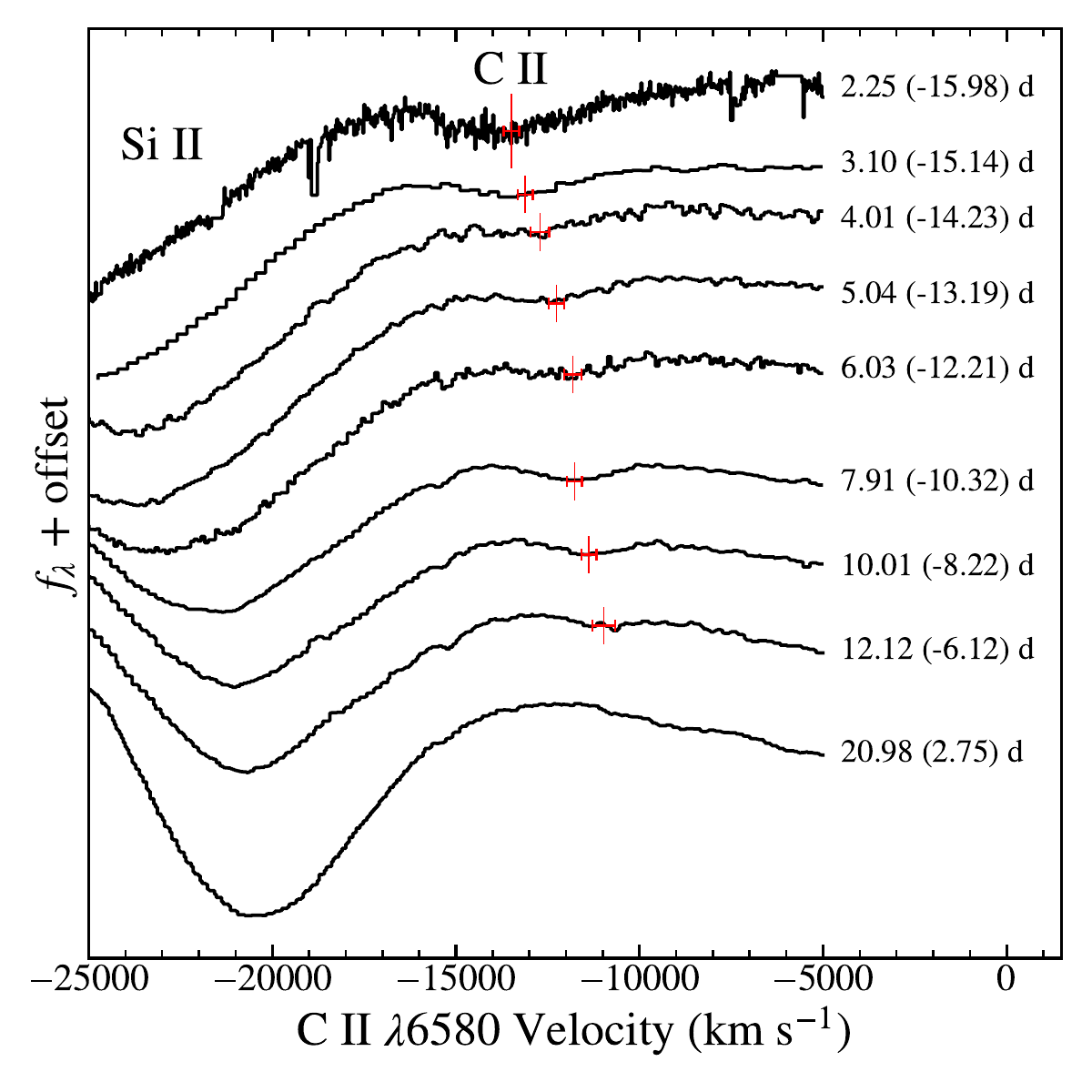}
\caption{The evolution of the \CII\ $\lambda6580$ feature with the velocity measurement marked with a red line with error bars at the centre of the line. The time since $t_{\rm fl}$ is shown along with time relative to peak in brackets. The Mookodi spectrum at \phasetfl{61347.84} d (\phase{61347.84} d) has been removed since it did not have high enough signal-to-noise.}
\label{fig:26ahvu_carbon}
\end{figure}

\begin{figure}
    \centering
    \includegraphics[width=\columnwidth]{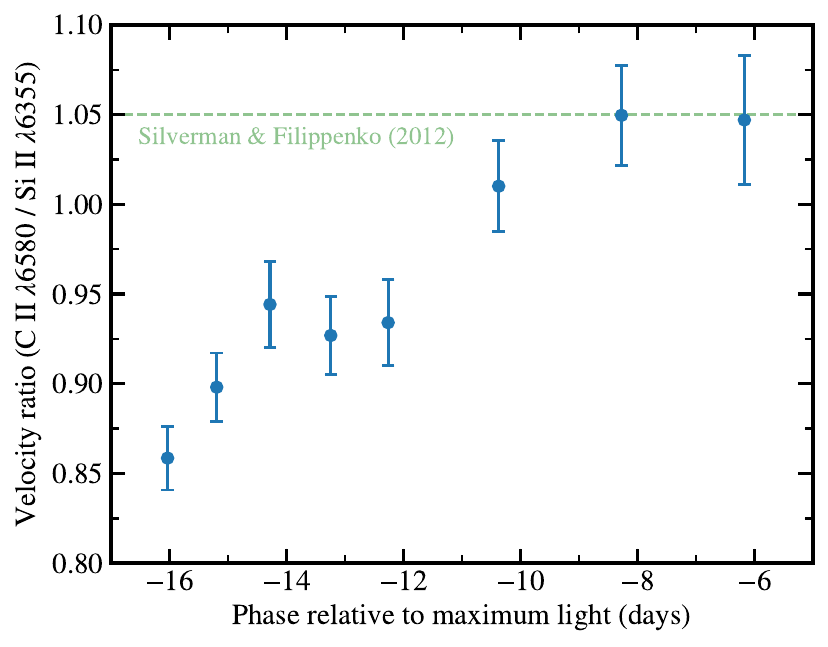}
    \caption{The evolution of the \CII\ $\lambda6580$ to \SiII\ $\lambda6355$ velocity ratio. The horizontal line indicates the median value from \protect{\citet{Silverman2012}}.}
    \label{fig:velocity_ratio}
\end{figure}

Figure \ref{fig:26ahvu_carbon} shows the \CII\ $\lambda6580$ feature region of the spectra of SN 2026ahvu, where the feature is visible in the earliest spectrum (\phase{61347.41} d) with the  latest detection in the last pre-maximum spectrum (\phase{61357.31} d). The velocities are seen to decrease with time from approximately 13,500 \kms\ in the first spectrum to approximately 11,000 \kms between these spectra (Table \ref{table:spectral_prop_log}). The feature is no longer visible in the +\phase{61366.21} d spectrum. At early times (before $-$10 d), the \CII\ velocities are lower than those of the \SiII\ 6355 \AA\ feature. This is not expected in models with simple stratified ejecta structures, where unburnt carbon is expected to reside predominantly outside the layers rich in intermediate-mass elements. However, the measured absorption velocities do not necessarily directly trace the radial abundance distribution, owing to differences in line formation and optical depth.
The evolution of the \CII\ $\lambda6580$ to \SiII\ $\lambda6355$ velocity ratio is shown in Figure~\ref{fig:velocity_ratio}. The ratio increases overall from $0.86\pm0.02$ at \phase{61347.41}\,d to $1.01\pm0.03$ at \phase{61353.09} d. At \phase{61355.20} and \phase{61357.31} d, the ratios are $1.05\pm0.03$ and $1.05\pm0.04$, respectively, consistent with the median of $\sim$1.05 reported by \citet{Silverman2012} for SNe~Ia. These \CII\ $\lambda6580$ velocities are consistent with the typical values seen for SNe Ia of 12,000 to 13,000 \kms\ \citep{Silverman2012}. Furthermore, \citet{Silverman2012} found that \CII\ features are detected in at least $\sim$30 per cent of SN Ia spectra obtained before $-5$ d relative to peak.

\section{Host Properties}
\label{sec:host}

\subsection{Distance}
\label{sec:host_distance}

Distance estimates to NGC 1433 vary considerably across the literature. \cite{Sabbi_2018} estimated a TRGB $I$-band distance of $9.1\pm1.0$\,Mpc using \textit{Hubble Space Telescope} \textit{(HST)} observations (\textit{F814W} band). However, they suggested that crowding and metallicity make this value uncertain and may be an underestimation.  \cite{Tikhonov2020} suggested that the measurements from  \cite{Sabbi_2018} suffered from contamination of AGB stars, and that the true measurement of the TRGB lies about a magnitude fainter in the \textit{I} band ($I = 26.72$ instead of $I = 25.7$\,mag), giving a distance estimate of $14.15\pm1.15$\,Mpc ($\mu = 30.75 \pm 0.18$\,mag). \cite{Scheuermann2022} provide a PNLF distance of $18.94^{+0.39}_{-0.56}$\,Mpc ($\mu = 31.39^{+0.04}_{-0.07}$\,mag) using the Multi-Unit Spectroscopic Explorer \citep[MUSE;][]{Bacon2010} on the Very Large Telescope (VLT), in clear discrepancy with the earlier values. They also acknowledge the problem with contamination from AGB stars in the estimate from \cite{Sabbi_2018}. More recently, \cite{Jacoby2024} reanalysed the estimates from \cite{Scheuermann2022} using the same data and recovered a similar distance estimate to them ($19.2\pm0.7$\,Mpc). They acknowledge different systematics affecting their estimate and test several methods to mitigate these, producing different distances, although none of them is consistent with the TRGB value from \cite{Tikhonov2020}. The PNLF works do not mention the estimate from \cite{Tikhonov2020}.

To further test the distance estimates, we use the SN light-curve peak brightness. The TRGB distance of $14.15\pm1.15$\,Mpc \cite[][]{Tikhonov2020}  provides a peak absolute magnitude in the $B$ band of $M_{B, \rm max} = -18.90\pm0.18$\,mag for SN 2026ahvu (see Section~\ref{sec:light_curve}), whilst the PNLF estimates would give a peak $\sim0.6$\,mag brighter. The ZTF SN Ia DR2 volume-limited sample has a median $M_{B, \rm max} \simeq -19.00$\,mag (without correction for stretch or colour), for an assumed flat $\Lambda$CDM cosmology with $H_0 = 70$\,km/s/Mpc\footnote{A shift in 1\,km/s/Mpc in $H_0$ is equivalent to $\sim0.03$\,mag in distance modulus.}.

We can also estimate the distance to SN 2026ahvu using its light-curve parameters, by combining the Tripp relation,
$\mu = m_{B, \rm max} - M_{B, \rm max} + \alpha x_1 - \beta c$ \citep{Tripp1998}, with previously determined values of $M_{B, \rm max}$, $\alpha$ and $\beta$. If we use the values from the SH0ES \citep{Riess2022} and Pantheon+ samples \citep{Brout2021, Brout2022} of $M_{B, \rm max}=-19.253 \pm 0.027$\,mag, $\alpha=0.148 \pm 0.004$ and $\beta=3.09 \pm 0.04$\footnote{Note these parameters are based on SALT2 fits using the \cite{Brout2022b} model within the SNANA framework \citep{Kessler2009}.} with the full light-curve fit values from Section \ref{sec:light_curve} of 
$x_1 =$\SALTxfull, 
$c =$\SALTcfull, and 
$m_{B,\rm max} =$ \SALTmBfull, then we get 
$\mu=$ \SALTmufull\ mag (excluding intrinsic scatter), equivalent to $D=$\SALTDfull\ Mpc. This value agrees better with the PNLF distance (18.94\,Mpc) than with the TRGB distance, although the significance of the discrepancy is reduced when accounting for the intrinsic scatter of standardised SN Ia luminosities and calibration uncertainties.

Alternatively, we can compare with the SN Ia TITAN sample from ATLAS \citep[][Murakami et al. {\em in prep.}]{Marlin2026,Tweddle2026}, which have preliminarily measured $\alpha=$\TITANalpha\ and $\beta$=\TITANbeta, before bias corrections from simulations.  However, TITAN have not yet finalised their $M_{B, \rm max}$, which requires the bias-corrected Hubble diagram. Assuming the same $M_{B, \rm max}$ as above from SH0ES and Pantheon+ \citep{Riess2022, Brout2021, Brout2022} and using  $x_1$=\SALTx\ and $c$=\SALTc, and $m_{B,\rm max} =$\SALTmB\ mag from Section \ref{sec:light_curve} leads to $\mu=$\SALTmu\ mag and $D=$\SALTD\,Mpc,
i.e. closer to the estimate from \cite{Tikhonov2020} of 14.15\,Mpc. We note that the difference in distances derived using the Tripp relation may primarily arise from the different $m_B$ values (${\sim}0.24$\,mag), which result from different fitting frameworks (\texttt{SNANA} vs.~\texttt{sncosmo}) and photometric calibrations.

The TRGB distance of $14.15\pm1.15$\,Mpc ($\mu = 30.75 \pm 0.18$ mag) from \cite{Tikhonov2020} uses a well-established technique widely used to measure distances to nearby SN Ia host galaxies and calibrate the SN Ia luminosity scale for cosmology \citep[e.g.][]{2001ApJ...553...47F,Mould2008,Mould2009, Jang2017,Freedman2019,Freedman2020,Hoyt2021,Anand2022,Freedman2025}. The published PNLF distance estimates for NGC~1433 are more precise (e.g., $18.94^{+0.39}_{-0.56}$\,Mpc; $\mu = 31.39^{+0.04}_{-0.07}$\,mag), but not necessarily more accurate. Although the PNLF method has also been used to calibrate the SN Ia luminosity scale, its theoretical foundation remains less well understood than that of other distance indicators and is known to suffer from different systematics, some producing an overestimation of the derived distance \citep{Ciardullo2002, Ciardullo2022, Jacoby2024}. 

From all the SN distance estimates, we strongly disfavour the original TRGB low distance of $9.1\pm1.0$\,Mpc \citep{Sabbi_2018}.  At this distance, SN\,2026ahvu would be significantly subluminous, which is disfavoured by the stretch and colour measured in comparison with the literature.
Our SN distance estimates ($\sim$15.6 -- 17.8 Mpc) and the independent distance estimates from the literature ($\sim$14.2 -- 18.9 Mpc) are broadly consistent.  
However, the difference between the SN-based distance estimates highlights their sensitivity to the adopted photometric calibration, light-curve model training, wavelength coverage and population-level standardisation parameters ($\alpha$, $\beta$, $M_{B, \rm max}$). The peak $m_{B}$ values inferred from the two SALT3 analyses differ by $\sim$0.20 mag. We consider both SN-independent distances where appropriate in our analysis.  

\subsection{Photometry and SED fitting}
\label{host_props}
Local photometry was measured with HostPhot \citep[v3.2.4][]{MullerBravo2022} in a circular aperture of 1 kpc radius (14.58'' for TRGB distance and 10.89" for the PNLF one) centred on the SN.  This relatively small aperture is commonly used for nearby galaxies \citep[e.g.][]{Rigault2020}. The images used are GALEX far- and near-UV \citep{Martin2005}, Legacy Survey DR10 $grz$ \citep{Arjun2019}, 2MASS $JHK_s$ \citep{Jarrett2000} and unWISE $W1/W2$ \citep{Wright2010, Lang2014}.  The photometry is corrected for Milky Way extinction using the values given in Section \ref{sec:phot}.
Global photometry used 15' cutouts and the foreground stars were masked using a Legacy Survey $grz$ coadded image. A common elliptical aperture was then calculated from the coadded image and applied to the rest of the images.

\begin{figure}
  \includegraphics[width=\columnwidth]{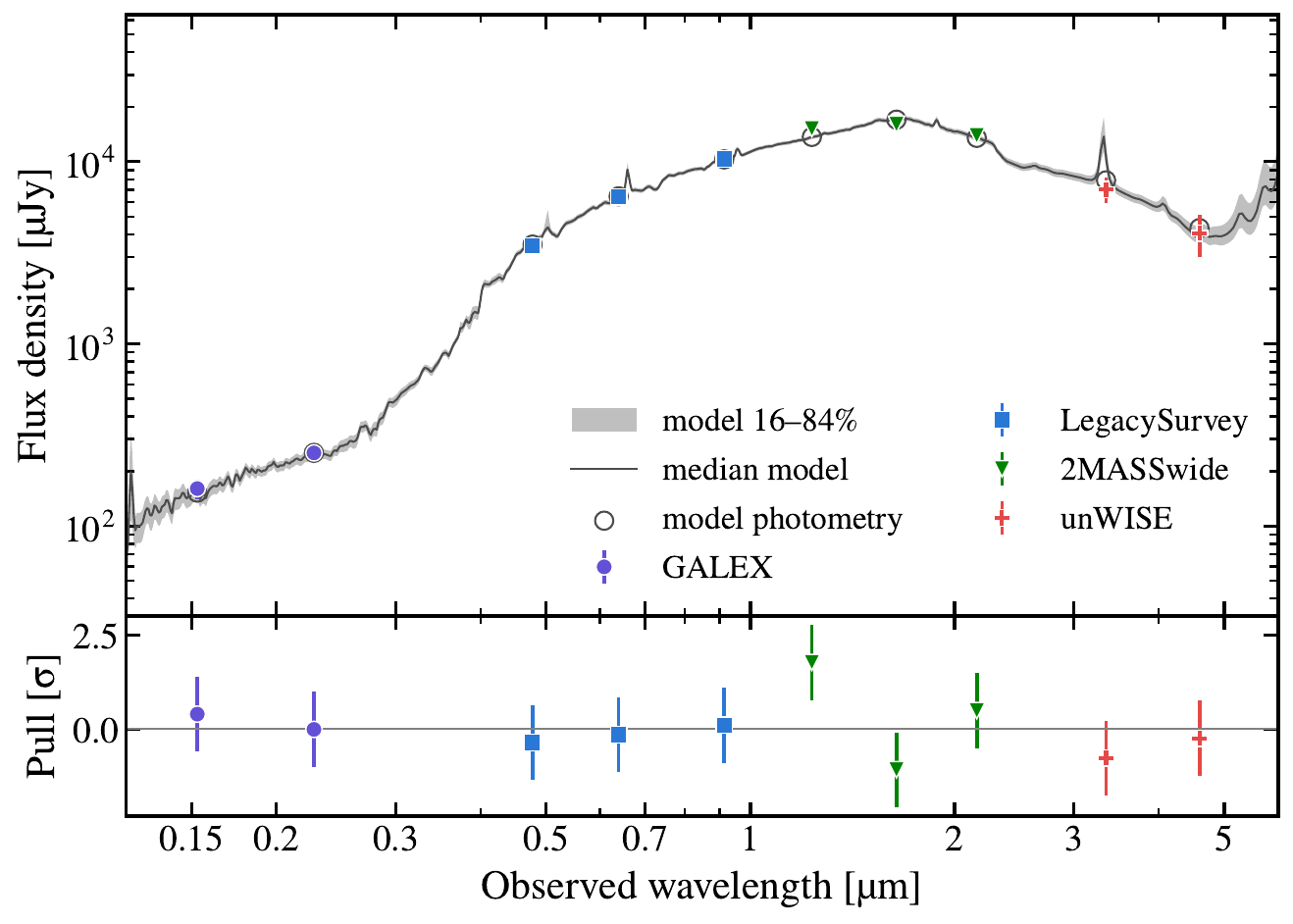}
  \caption{SED fit (Prospector) to the local environment photometry (HostPhot) of SN 2026ahvu using a 1 kpc circular aperture assuming the TRGB distance from \protect{\citet{Tikhonov2020}}.}
  \label{fig:host_fit}
\end{figure}

The local and global photometry was fitted with Prospector \citep{Leja2017, Johnson2021} using the Flexible Stellar Population Synthesis code \citep[FSPS;][]{Conroy2009, Conroy2010}, with a 0.05 mag error floor added to all bands. 
MUSE spectra (see Section \ref{sec:host_specanalysis}) are available for the local fit but the wavelength coverage overlaps with the Legacy Survey DR10 data so is not included. We used MESA Isochrones and Stellar Tracks \citep[MIST;][]{Choi2016, Dotter2016}, 
a \cite{Chabrier2003} initial mass function, and a delayed-$\tau$ star-formation history (SFR $\sim t\,\text{exp}(-t/\tau)$; following \citealt{Schulze2021}). Dust attenuation follows the two-component model of Prospector-$\alpha$ \citep{Leja2017}, used by Blast \citep{Jones2024} and FrankenBlast \citep{Nugent2026}. We use default values for the rest of the parameters. The input tested both luminosity distance estimates from Section \ref{sec:host_distance}.
The following are free parameters in the Prospector fit: formed mass (log-uniform), stellar metallicity (FSPS grid, 0.25 dex steps from -2.14 to +0.11), age (0.01 Gyr to the age of the Universe), $\tau$ (log-uniform 0.1--30 Gyr), dust optical depth (0--2) and attenuation slope (-1 to 0.4). The global fit uses a joint prior on mass and metallicity following the \cite{Gallazzi2005} relation, as in Prospector-$\alpha$ \citep{Leja2019}; the local fit uses the same relation evaluated at the global stellar mass of NGC 1433. The posteriors were sampled with \textssc{dynesty} \citep{Speagle2020}. The resulting spectral energy distribution (SED) fit  to the local host environment is shown in Figure~\ref{fig:host_fit}. This is assuming the TRGB distance, but a very similar fit is found for the PNLF distance and results for both are discussed in Section \ref{sec:host_global_local}. 

\begin{table}
\centering
\caption{Local and global properties of the host.}
\label{tab:host}
\begin{tabular}{lcc}
\hline\hline
Property & Local & Global \\
\hline
\multicolumn{3}{c}{TRGB ($14.15 \pm 1.15$\,Mpc)} \\
\hline
$\log(M_\ast/\mathrm{M}_\odot)$            & $8.61^{+0.07}_{-0.11}$    & $10.46^{+0.09}_{-0.11}$ \\
$\log(\mathrm{sSFR}/\mathrm{yr}^{-1})$     & $-10.25^{+0.26}_{-0.21}$  & $-10.37^{+0.27}_{-0.25}$ \\
$t_{\rm mw}$ (Gyr)                         & $5.6^{+1.4}_{-2.0}$       & $5.6^{+1.6}_{-2.1}$ \\
$\log(Z_\ast/\mathrm{Z}_\odot)$            & $0.00 \pm 0.18$           & $-0.04 \pm 0.19$ \\
$A_V$ (mag)                                & $0.57^{+0.18}_{-0.14}$    & $0.49 \pm 0.12$ \\
\hline
\multicolumn{3}{c}{PNLF ($18.94^{+0.39}_{-0.56}$\,Mpc)} \\
\hline
$\log(M_\ast/\mathrm{M}_\odot)$            & $8.63^{+0.07}_{-0.08}$    & $10.72^{+0.09}_{-0.10}$ \\
$\log(\mathrm{sSFR}/\mathrm{yr}^{-1})$     & $-10.40^{+0.29}_{-0.23}$  & $-10.32^{+0.24}_{-0.28}$ \\
$t_{\rm mw}$ (Gyr)                         & $6.2^{+1.6}_{-1.8}$       & $5.9^{+1.7}_{-2.0}$ \\
$\log(Z_\ast/\mathrm{Z}_\odot)$            & $0.01 \pm 0.17$           & $-0.07 \pm 0.17$ \\
$A_V$ (mag)                                & $0.44^{+0.20}_{-0.15}$    & $0.49^{+0.12}_{-0.11}$ \\
\hline
\end{tabular}
\begin{tablenotes}
\item Note: TRGB distance from \citet{Tikhonov2020}; PNLF distance from \citet{Scheuermann2022}. The local aperture is 1\,kpc radius at each distance. The distance uncertainties are not included above; they add $\pm0.07$\,dex (TRGB) and $^{+0.02}_{-0.03}$\,dex (PNLF) to the stellar masses and SFRs. $t_{\rm mw}$: mass-weighted age.
\end{tablenotes}
\end{table}

\subsection{Global and Local properties}
\label{sec:host_global_local}

Table \ref{tab:host} presents the Prospector fit values to the local and global photometry for our two distances. Our results suggest that NGC 1433 is a typical SN Ia host. Its stellar mass, log$(M_{\star}/M_{\odot})\sim10.46$--$10.72$, is slightly more massive than the median of the volume-limited ZTF SN Ia DR2 sample \citep[$10.08$;][]{Rigault2025}. It is also above, but closer to the median of $10.22$ of the TITAN Data Release 1 host galaxy catalogue \citep{Tweddle2026}. Its sSFR (log(sSFR)$ \sim -10.37 - -10.32\ $yr$^{-1}$) lies somewhat close to the TITAN median of $-$10.12 yr$^{-1}$. 

The local SN environment is also standard for a SN Ia. Within 1 kpc, the local stellar mass (log$(M_{\star}/M_{\odot})=8.61$--$8.63$) is larger than the median of the SNfactory sample \citep[8.0;][]{Rigault2020}. Its local specific star formation rate, sSFR (log(sSFR) $= -10.40$ to $-10.25$ yr$^{-1}$ within 1 kpc) is above the $-$10.82 yr$^{-1}$ threshold that \cite{Rigault2020} use to separate SNe Ia in locally star-forming environments from those in passive ones. Interestingly, the local extinction, $A_V=0.44$--$0.57$\,mag, is somewhat high but likely lies in the background of the SN as no clear traces of extinction are seen from the observations along the line of sight of the SN (see Section \ref{sec:host_extinction} and the discussion in Section \ref{sec:discussion}). Although the inferred global stellar mass differs by$\sim$0.25 dex between the two adopted distances, the overall interpretation of the local and global host-galaxy properties remains unchanged.

The stellar metallicities from the SED fits (log$(Z_{\star}/Z_{\odot}) \approx 0.0$ locally and in the range of $-0.07$ to $-0.04$ globally) are consistent with solar although with large uncertainties. This value is typical of the near-solar environments of SNe Ia \citep{Galbany2018}.

\subsection{Spectral analysis}
\label{sec:host_specanalysis}

To further investigate the local environmental properties of SN 2026ahvu, we extracted a spectrum within a circular aperture of diameter $2\arcsec$ centred on the SN position from the archival PHANGS--MUSE cube \citep{Emsellem2022}. The stellar continuum and nebular emission lines were fitted using the penalized pixel-fitting (pPXF) method \citep{Cappellari2023}, adopting FSPS stellar population templates and Gaussian emission-line profiles. The SN-centred spectrum has a rest-frame H$\alpha$ equivalent width of only $1.53\,\AA$ and exhibits composite-like line ratios in the [\ion{N}{II}] BPT diagram. Given the weak nebular emission and the potential contribution from ionisation sources other than young massive stars, we do not consider the gas-phase oxygen abundance derived at the SN position to be reliable. Instead, applying the N$_2$S$_2$H$\alpha$ calibration of \citet{Dopita2016} (hereafter D16) to the emission-line fluxes tabulated by \citet{Groves2023} for the nearby \ion{H}{II} region NGC~1433\_454, located $5.595\arcsec$ ($\sim384\,\mathrm{pc}$ in projection) from the SN, gives $12+\log(\mathrm{O/H})=8.768\pm0.004$.

\citet{Galbany2018} investigated gas-phase oxygen abundances at the positions of SNe~Ia using spectra extracted with a nominal aperture diameter of $1\,\mathrm{kpc}$. They found a mean SN~Ia explosion-site oxygen abundance of $12+\log(\mathrm{O/H})=8.643\pm0.025$ on the D16 scale. To match their aperture, we repeated the extraction and analysis with a diameter of $1\,\mathrm{kpc}$ ($14.58\arcsec$ at an adopted distance of 14.15 Mpc). This aperture includes NGC~1433\_454 and gives $12+\log(\mathrm{O/H})=8.71\pm0.02$, approximately $0.07$ dex above the PISCO mean. The spectrum extracted within this aperture also exhibits composite-like line ratios in the [\ion{N}{II}] BPT diagram, and we therefore treat the derived abundance as indicative. At the alternative distance of 18.94 Mpc, the $1\,\mathrm{kpc}$ aperture has a diameter of $10.89\arcsec$ and yields the same D16 abundance to the quoted precision, $12+\log(\mathrm{O/H})=8.71\pm0.02$, with composite-like [\ion{N}{II}] BPT line ratios. Together, these measurements suggest that SN 2026ahvu occurred in an environment with a gas-phase oxygen abundance slightly above the PISCO SN~Ia mean, although the abundance at the precise explosion site remains poorly constrained. The quoted uncertainties reflect only the propagated emission-line flux errors and do not account for systematic uncertainties associated with the calibration or the ionisation conditions.

\subsection{Host extinction}
\label{sec:host_extinction}
Accurately estimating how much a SN is affected by host extinction is not straightforward, as it has to be inferred from its effect on observables rather than be measured directly. Various methods exist, each having their own (dis)advantages \citep[see e.g.][and references therein]{Terwel_24gy}. Here we use two different methods to infer the amount of host extinction: narrow \ion{Na}{I} D absorption features and spectral matching.

\begin{figure}
    \centering
    \includegraphics[width=\columnwidth]{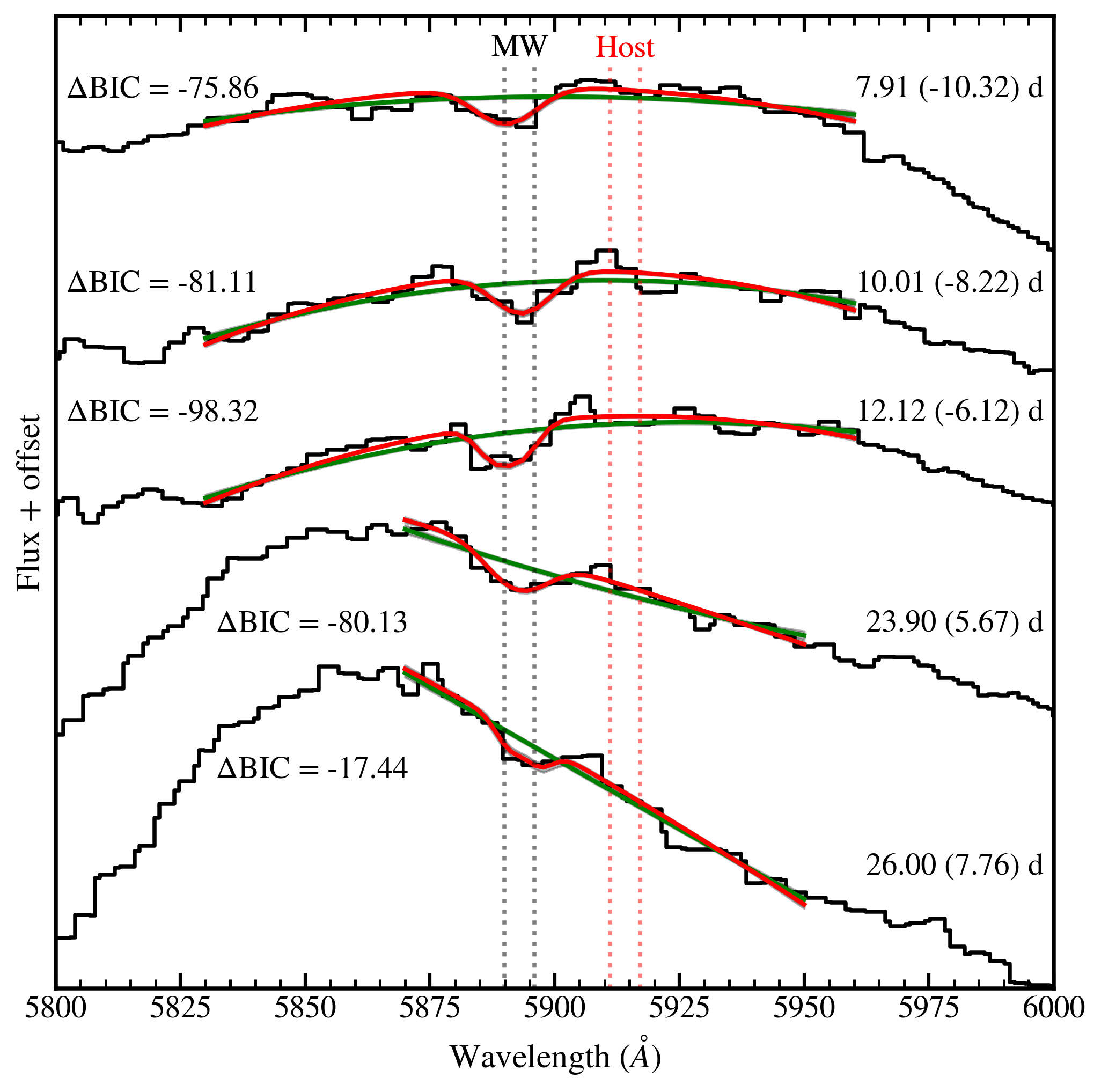}
    \caption{\ion{Na}{I} D fits at five epochs. The EFOSC2 spectra are shown in black, the continuum only fits in green, and the continuum with one doublet from the MW at $z=0$ in red. $1\sigma$ fit uncertainties are shown in grey bands. Improvements between the green and red fits are noted as $\Delta BIC=BIC_{red}-BIC_{green}$. No \ion{Na}{I} D absorption due to the host galaxy of SN 2026ahvu is seen (red vertical lines). }
    \label{fig:NaID_fits}
\end{figure}

In the \ion{Na}{I} D method the absorption doublet (5889.95, 5895.92 \AA) is used as a tracer for the amount of interstellar dust, relying on an empirical relation between the strength of the absorption line and \textit{E(B-V)} detailed in \cite{poznanski_Na_ID}. We model the \ion{Na}{I} D region between 5830 \AA\ to 5960 \AA\ with a second order polynomial and up to two doublets at different redshifts to account for both MW and host galaxy absorption.  The best model out of no \ion{Na}{I} D, MW or host galaxy only, or both, is chosen as the one with the lowest Bayesian information criterion (BIC) statistic, which compares fits while punishing models with more degrees of freedom. A difference $\Delta BIC<-5$ signifies a significantly favoured model \citep{bic}. We fit the model to EFOSC2 Grism 11+16 spectra, as these are the only spectra with high enough resolution and S/N for significant detections of \ion{Na}{I} D. The first EFOSC2 spectrum (MJD 61348.26, Grism 13) is excluded as the \ion{Na}{I} D doublet is blended with \ion{Si}{II} from the SN, while another EFOSC2 spectrum (MJD 61366.21) is also removed due to a lower S/N. In all five spectra, a MW component at $z=0$, with no host galaxy component, is preferred, as shown in Fig.~\ref{fig:NaID_fits}. 

We calculate the EWs of the \ion{Na}{I} D lines and using eqn.~9 of \citet{poznanski_Na_ID} find E(B$-$V)$_{MW}=0.032\pm0.007$ mag. The extinction inferred from \ion{Na}{I} D absorption is higher than that estimated from the MW dust maps, although the empirical \ion{Na}{I} D relation is subject to considerable intrinsic scatter. No significant \ion{Na}{I} D feature is detected at the host redshift (fitted amplitude $<3\sigma$, $\Delta BIC > -5$ for all fits), suggesting that E(B$-$V)$_{host}$ is significantly lower. We scale the detected MW \ion{Na}{I} D feature amplitude to a $3\sigma$ ($5\sigma$) detection and use these EWs to put an upper limit to E(B$-$V)$_{host}$. Doing so we find E(B$-$V)$_{host}\leq0.020$ mag at $3\sigma$ (E(B$-$V)$_{host}\leq0.025$ mag at $5\sigma$). These limits reflect the detectability of \ion{Na}{I} D  absorption and do not account for the full intrinsic scatter in the empirical relation between \ion{Na}{I} D  equivalent width and dust extinction.

The spectral matching method for estimating the host extinction relies on comparing the spectra of a SN to those of a similar SN with negligible or known host extinction. Any differences can then be mainly attributed to host extinction \citep[see][for more details on this method]{Terwel_24gy}. As stated in Section~\ref{sec:spec_prop}, the spectra of SN~2026ahvu match well to those of SN~2011fe, which we use as the comparison object. After applying the extinction corrections to SN~2011fe \citep[E(B$-$V)$_{host} = 0.014\pm0.002$ mag,][]{Patat_11fe} we find that no host extinction correction is required for SN 2026ahvu to match SN 2011fe. Unfortunately this method does not allow us to estimate an upper limit, only say that it is likely negligible.

\section{Spectral comparison to simulations}
\label{sec:comp_sims}

\begin{figure}
    \centering
    \includegraphics[width=\columnwidth]{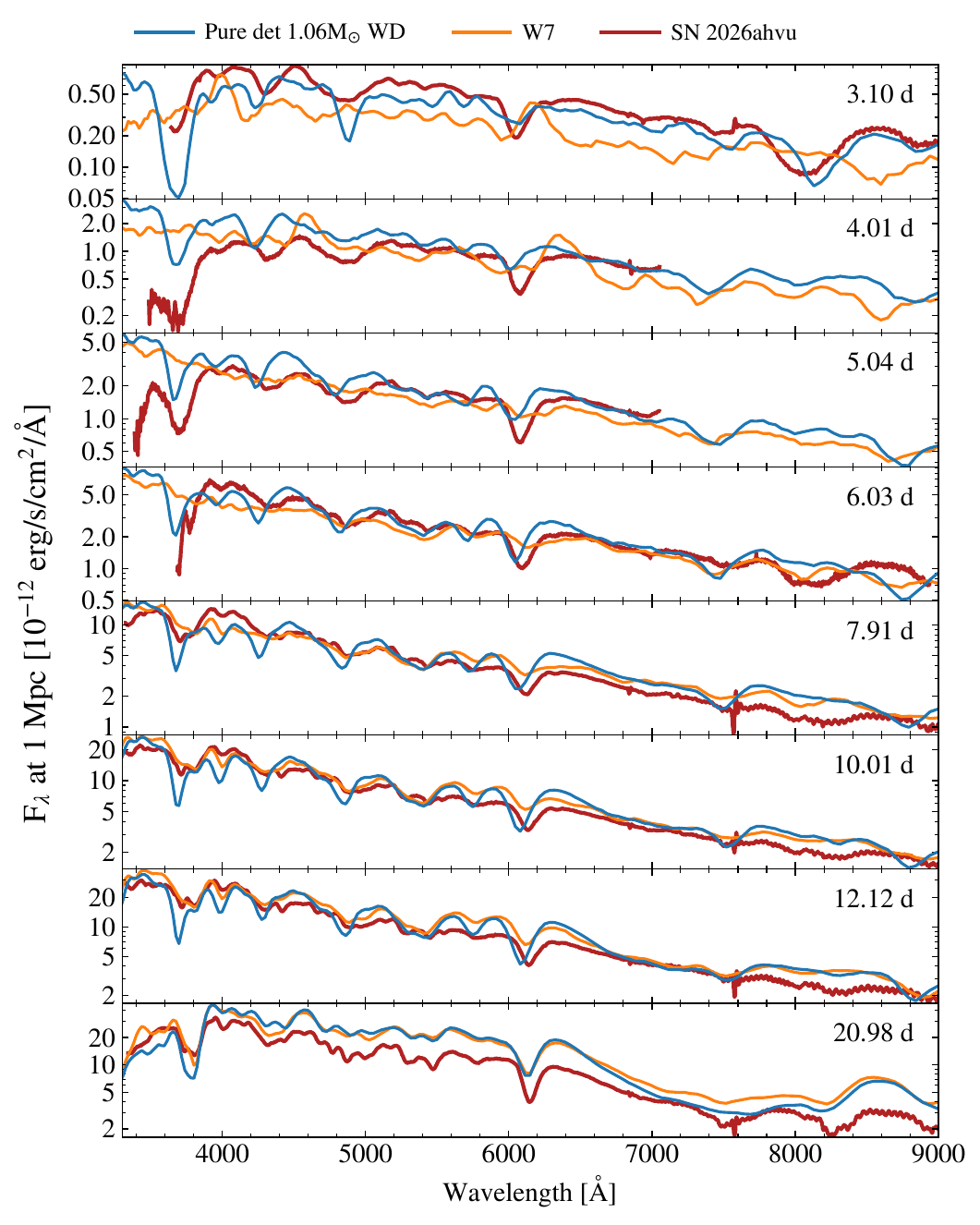}
    \caption{Observed rest-frame spectra at a distance of 14.15 Mpc compared to simulated spectra both scaled to a reference distance of 1 Mpc. The models are the pure detonation of a sub-Chandrasekhar mass CO white dwarf \protect{\citep{sim2010a}} and the W7 deflagration of a Chandrasekhar mass CO white dwarf \protect{\citep{nomoto1984a}}.}
    \label{fig:model_spec_series}
\end{figure}

\begin{figure*}
    \centering
    \includegraphics[width=0.9\columnwidth]{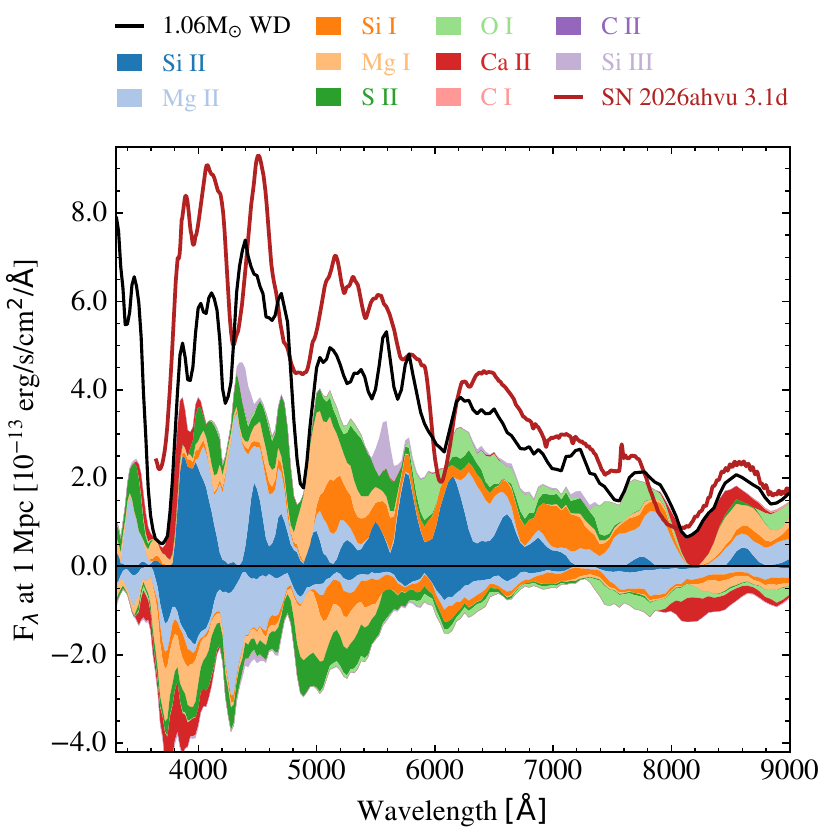}
    \includegraphics[width=0.9\columnwidth]{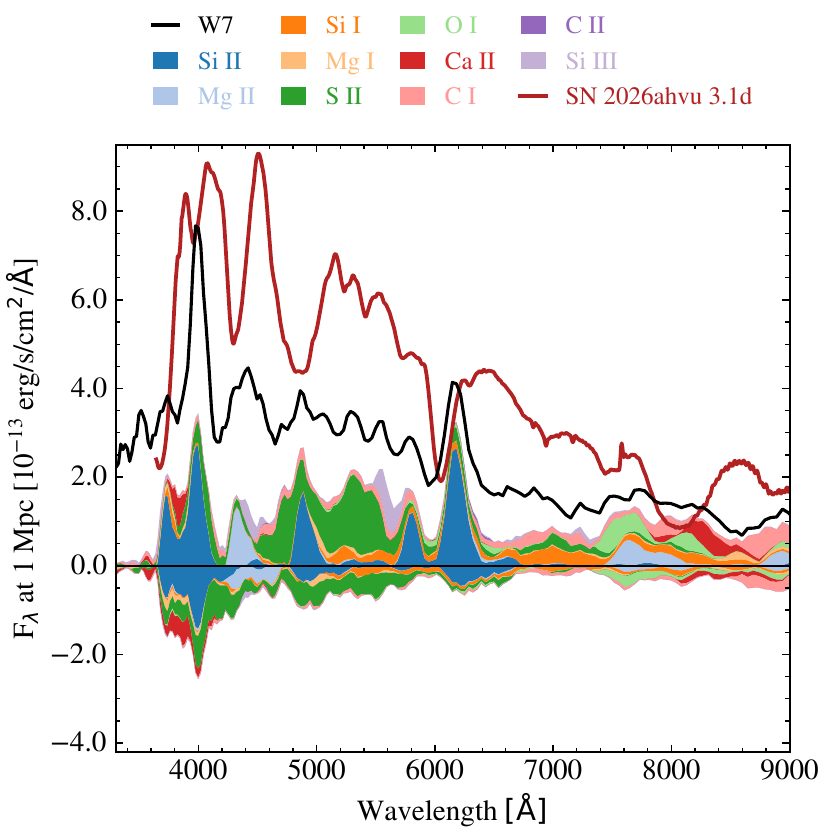}
    \caption{Simulated spectra (black line) around 3.1 d of the sub-Chandrasekhar mass model (left) and W7 (right) compared to the observed spectrum of SN 2026ahvu at 3.1 d (red line) assuming a distance of 14.15 Mpc. Colour coding indicates the key ions responsible for shaping the simulated spectra, with colours above zero corresponding to emission and those below corresponding to absorption.}
    \label{fig:spec_emission_absorption}
\end{figure*}

The time-dependent radiative transfer code \textsc{artis} \citep{sim2007a, kromer2009a} was used to simulate spectra for the 1.06~M$_\odot$ CO white dwarf pure detonation model of \citet{sim2010a}\footnote{Available on HESMA \citep{hesma2017} at \href{https://hesma.h-its.org/}{https://hesma.h-its.org/}} and the W7 deflagration of a Chandrasekhar mass CO white dwarf \citep{nomoto1984a, thielemann1986a}.
The pure detonation model was artificially ignited, without considering the ignition mechanism (e.g. an initial He shell detonation in the double detonation scenario).
We do not compare to the two day spectra since these simulations were not started early enough to model these. The simulations are based on local thermodynamic equilibrium (LTE) assumptions, but use the `detailed ionisation' treatment described by \citet{kromer2009a}. For details of how these simulations were carried out see \citet{Collins2021Thesis}. The observed spectra that have flux-calibrated to co-eval photometry are compared to simulations of the two explosion scenarios in Fig.~\ref{fig:model_spec_series}.
The spectra of SN~2026ahvu are shown assuming a distance of 14.15 Mpc. For the early spectra this distance gives a closer match to the model brightnesses while at 18.94 Mpc the observed spectra are brighter than the simulations. However, we note that by 20.98 d a distance of 18.94 Mpc (see Fig.~\ref{fig:model_spec_series_18.94}) gives a closer match in brightness to the simulations.

In Fig.~\ref{fig:spec_emission_absorption} we show the key ions responsible for shaping the simulated spectra around 3.1 d.
In \textsc{artis}, the last interaction of an escaping Monte Carlo packet (representing photons) is recorded. For each wavelength bin in the synthetic spectrum, we colour
code the area under the spectrum in proportion to the energy carried by packets in that wavelength bin whose last interaction
was with each ion shown. 
We also record the last absorption process undergone by each packet, before it was re-emitted and escaped the ejecta. We use these last recorded absorption processes to create an equivalent histogram beneath the x-axis to indicate the key absorption processes shaping the spectra (absorption/scattering/fluorescence).

The composition in the outer layers of these explosion models is substantially different, with spectral predictions between the models being most different at early times. 
The pure detonation model shows a better match to the early spectra. For W7, the \ion{Si}{II}, \ion{Ca}{II} and \ion{O}{I} absorption features are initially much too weak compared to the observations. While the pure detonation model does not provide a perfect match to these features, the absorption is stronger.
Neither model explains the observed \CII\ $\lambda6580$ feature. In the pure detonation model neither \ion{C}{II} nor \ion{C}{I} contribute to the spectra. W7 has much larger amounts of unburnt C in the outer ejecta, and does show contributions from mainly \ion{C}{I} around 3.1 d, with some weak contributions from \ion{C}{II}. From $\sim$4 d onwards, W7 shows \ion{C}{II} emission features, but the absorption components remain much weaker.
\CII\ $\lambda6580$ does not produce a detectable absorption feature in either model we consider here. 

\section{Discussion}
\label{sec:discussion}

\subsection{SN 2026ahvu: a very well constrained normal SN Ia}
The light curve of SN 2026ahvu resembles a normal SN Ia light curve. The SALT3 stretch and colour values are within the ranges seen for sample studies of SNe Ia \citep[e.g.][]{Ginolin2025a, Ginolin2025b}. Its rise time to peak of \absphase{\tfl}$\pm 0.09$ d is also consistent with previous normal SN Ia studies \citep{Hayden2010,Ganeshalingam2011,GonzalezGaitan2012,Miller2020}. Our estimate of $t_{\rm fl}$ of MJD \tfl$\pm$0.05 comes from fits to the early-time GOTO \textit{L} and ATLAS \textit{o} light curves. The rise of the light curves is wavelength dependent, with power-law indices of $\alpha_L = 2.33 \pm 0.04$ and index $\alpha_o = 1.76 \pm 0.04$. These values deviate from the originally suggested `fireball' $t^2$ power law rise that was seen in some smaller samples \citep{Riess1999,Ganeshalingam2011,GonzalezGaitan2012}. However, a larger diversity of SN Ia power law indices has been found in larger samples \citep{Firth2015,Miller2020} that could be due to variations in the \nick\ distribution in the ejecta \citep{Piro2013,Magee2020}.

The time of explosion inferred independently from the evolution of the \SiII\ 6355 \AA\ velocity is consistent with the estimate from the early photometry. This suggests that there is no significant dark phase \citep{Piro2013} between the explosion and the emergence of optical radiation. This may indicate that sufficient \nick\ is distributed relatively close to the surface of the ejecta to allow radiation to emerge shortly after explosion \citep{Piro2013}. Despite the similar spectral properties (presence of typical features, similar velocities and line strengths) observed for SN 2026ahvu and SN 2011fe, a dark phase of $\sim$1.4$\pm$0.5 d was inferred for SN 2011fe \citep{Mazzali2014}. If the inferred difference in dark-phase duration is physical, it may suggest variations in the distribution of radioactive material even among spectroscopically similar SNe Ia.

All our host extinction estimation methods suggest that E(B$-$V)$_{host}$ is negligible for SN 2026ahvu. The SALT3 fit does not suggest significant reddening, no \ion{Na}{I} D absorption features were found at the host redshift, and the spectra match well with other low-extinction SNe Ia. The local Prospector fit on the other hand suggests $A_V=0.44-0.57$ mag  at the SN location. This difference can be explained if SN 2026ahvu lies on the near side of the galaxy's dust distribution, since the attenuation inferred from the integrated stellar population is not necessarily representative of the extinction along the individual line of sight to the SN.  As the SN evolves more host extinction estimators will become available, especially those that use broadband photometry such as BayeSN \citep{bayesn22, bayesn24} and the Lira law \citep{lira_thesis, Phillips_rel2}. 

\subsection{Constraints on explosion scenarios}
With our excellent early photometric coverage in multiple filters, we can put tight constraints on the presence of an early flux excess, as has been done in \cite{Deckers2022,MBravo2026}. We find no evidence of a significant  ($>$3$\sigma$) positive deviation from our early power-law rises (Fig.~\ref{fig:lc_rise}). This disfavours scenarios, such as SN ejecta interacting with a  companion star, although the presence, or absence, of an excess in this scenario is highly viewing angle dependent \citep{Kasen2010, Magee2022}.  Some double-detonation models of a sub-Chandrasekhar-mass WD with a He shell also predict an early-excess \citep{noebauer2017a, Magee2021}. However, other double-detonation models with a thin He shell are able to reproduce observations without an apparent excess \citep{Boos2021, Shen2021}. Although models commonly predict an excess to be seen at bluer wavelengths, there is observational evidence for excess seen in redder bands, such as the $r$ band \citep[e.g.][]{Deckers2022,MBravo2026}. Therefore, these could in principle be observed in the GOTO-$L$ or ATLAS-$o$ bands.

The detection of \CII\ can also provide constraints on the explosion mechanism. Large amounts of unprocessed carbon can arise from a pure turbulent deflagration model \citep{Gamezo2003, Ropke2005, Ropke2007}, whereas much of this remaining carbon can be burnt if the deflagration is followed by a detonation phase \citep{Hoflich2002, Kasen2009}. The formation of \CII\ $\lambda6580$ has previously been discussed in explosion models \citep[e.g.][]{dessart2014a, baron2015a}.
Neither the sub-Chandrasekhar-mass pure detonation nor the Chandrasekhar-mass W7 deflagration model considered in Section \ref{sec:comp_sims} reproduce the observed \CII\ absorption. Despite the larger amount of unburnt carbon in the outer ejecta of the W7 model compared to the sub-Chandrasekhar mass model studied, the observed \CII\ absorption is not reproduced.  Double-detonation models do show \ion{C}{II} contributions in their early spectra \citep[e.g.][]{collins2023a, callan2025a} and therefore, this lack of \ion{C}{II} in the pure detonation model does not rule out sub-Chandrasekhar-mass explosion models. More modern Chandrasekhar models may also match better than W7 \citep{Blondin2013,Pakmor2024}.

The relative evolution of the \CII\ and \SiII\ 6355 \AA\ velocities in SN 2026ahvu can also provide constraints on the structure of the ejecta. At the earliest epochs, the ratio of the measured \CII\ to \SiII\  velocities is $\sim$0.9, increasing to values close to one at phases later than $-$10 d relative to maximum light. Although the absorption velocities cannot be directly associated with the radial abundance distribution of the corresponding elements, this evolution provides an additional observable against which explosion models can be tested. It also highlights the importance of the ionisation and excitation conditions within the ejecta, in addition to the carbon abundance and its distribution, when interpreting the presence or absence of optical carbon features. The LTE assumptions adopted in the simulations presented here may also affect the predicted strengths of these features. The spectra of SN 2026ahvu should be modelled in future with more modern, realistic explosion models such as Chandrasekhar mass delayed detonation models \citep{Khokhlov1991,Blondin2013,Pakmor2024} and realistic sub-Chandrasekhar mass models, such as the double-detonation \citep{Nomoto1982,Bildsten2007,Shen2014,pakmor2022a}.

\subsection{Distance estimates and the host galaxy}
The host properties of SN 2026ahvu are largely consistent with those of normal SN Ia hosts, such as the ZTF SN Ia DR2 and ATLAS TITAN DR1 samples. The global stellar mass of NGC 1433 is slightly higher than the median of these samples, and the local environment of the SN is consistent with a star-forming region with approximately solar metallicity. Despite the differences in the inferred luminosity distance to NGC 1433, the overall interpretation of the local environment of SN 2026ahvu remains largely unchanged.

The discrepancy between the TRGB and PNLF distance estimates also has important implications for the physical interpretation of SN 2026ahvu. The difference of $\sim$0.6 mag in the inferred peak absolute magnitude corresponds to a factor of $\sim$1.8 in the luminosity of the SN. This introduces a substantial uncertainty in comparisons of the observed absolute luminosity with explosion model predictions and would also affect estimates of the mass of radioactive $^{56}$Ni synthesised in the explosion. Nevertheless, the observed colour evolution, spectral line velocities and relative strengths of the absorption features provide important distance-independent constraints on the explosion models.

The normal photometric and spectroscopic properties of SN 2026ahvu, together with the lack of evidence for significant host-galaxy extinction, strongly disfavour the original TRGB distance of $\sim$9 Mpc -- it would be significantly too faint at this distance. However, the exact distance inferred from the SN light curve depends on the adopted light-curve model and standardisation parameters. We have identified $\sim$0.24 mag difference in the $m_{B, \rm max}$ determined from different methodologies used in the light-curve fitting and different internal photometric calibration, as discussed in Section \ref{sec:host_distance}. Furthermore, the intrinsic luminosity scatter remaining after SN Ia standardisation limits the precision with which a distance to an individual SN Ia can be inferred. Therefore, we cannot robustly distinguish between the revised TRGB and PNLF distances on the basis of the SN observations alone. SN 2026ahvu represents a promising addition to the sample of nearby SNe Ia that can be used to calibrate the SN Ia luminosity scale, provided that a robust distance to its host galaxy can be established independently of the SN. Future observations of resolved stellar populations in NGC 1433, particularly with \textit{JWST}, could provide more reliable TRGB measurements and potentially complementary distance estimates from other stellar distance indicators. Such measurements would not only be valuable for the cosmological calibration of SN 2026ahvu but would also improve our understanding of its intrinsic luminosity and provide tighter constraints on comparisons with explosion models.

\section{Conclusions}
\label{sec:conclusion}

We have presented the early photometric and spectroscopic evolution of the nearby SN Ia SN 2026ahvu, with photometric observations beginning within approximately one day of estimated first light and spectroscopic coverage commencing just 2.25 d after first light. Its photometric and spectroscopic properties are consistent with those of the bulk population of normal SNe Ia, with no evidence of an early flux excess and negligible host-galaxy extinction. The early photometric observations allow us to constrain the time of first light to a formal statistical precision of approximately one hour, with a rest-frame rise time to maximum light of \absphase{\tfl}$\pm 0.09$ d. The explosion epoch independently inferred from the evolution of the Si II velocity is consistent with the time of first light, with no statistically significant evidence for a dark phase.

The presence of the optical \CII\ absorption in the early spectra, together with its velocity evolution relative to \SiII\ 6355 \AA, provides useful constraints on the composition and structure of the outer ejecta. Neither of the two explosion models considered here reproduces the observed \CII\  absorption, motivating further investigation with more modern explosion models.

The normal photometric and spectroscopic properties of SN 2026ahvu strongly disfavour the previously estimated distance of approximately 9 Mpc to NGC 1433, although the SN observations alone cannot robustly distinguish between the larger TRGB and PNLF distance estimates. Resolving this discrepancy would enable more stringent comparisons with explosion model predictions and potentially allow SN 2026ahvu to contribute to the calibration of the SN Ia luminosity scale.

The combination of its proximity, exceptionally early discovery, and high-quality, high-cadence observations makes SN 2026ahvu a valuable benchmark for studying the intrinsic evolution of normal SNe Ia. The data set presented here provides an excellent opportunity for detailed radiative transfer and explosion modelling.  Continued photometric and spectroscopic monitoring, particularly into the nebular phase and at a broader range of wavelengths, will complement these early observations and further establish SN 2026ahvu as an important reference object for both physical and cosmological studies of SNe Ia.

\begin{acknowledgements}

RS, TMB, UB, JHT, KM, CC, and EM acknowledge support from the Horizon Europe European Research
Council (ERC) under grant No.~101125877.

SJS, KWS, SS, and HS acknowledge funding from the Science and
Technology Facilities Council (STFC) through grants ST/Y001605/1
and ST/X001253/1, a Royal Society Research Professorship, and the
Hintze Family Charitable Foundation.

CL acknowledges support from the Oxford Hintze Centre for
Astrophysical Surveys, which is funded through generous support
from the Hintze Family Charitable Foundation.

JDL and MP acknowledge support from a UK Research and Innovation
Future Leaders Fellowship (grant reference UKRI1062).

CD acknowledges support from an Irish Research Council Scholarship. 

NR is supported by a Northwestern University Presidential Fellowship.

KA is supported by the Science and Technology Facilities Council
(STFC) through grant ST/X001121/1.

SdW and SN are supported by a research grant (VIL60862) from
VILLUM FONDEN.

This work is based on observations made at the South African
Astronomical Observatory (SAAO), which is funded by the South
African National Research Foundation (NRF).

LG acknowledges financial support from MCIN and AEI
10.13039/501100011033 under projects PID2023-151307NB-I00 and
CEX2020-001058-M, and from the MaX-CSIC Excellence Award
MaX4-SOMMA-ICE.

WJ-G is supported by NASA through Hubble Fellowship grant
HSTHF2-51558.001-A awarded by the Space Telescope Science Institute,
which is operated for NASA by the Association of Universities for
Research in Astronomy, Inc., under contract NAS5-26555.

DOJ acknowledges support from NSF grants AST-2407632, AST-2429450,
and AST-2510993, NASA grants 80NSSC24M0023 and 80NSSC24K0353,
and HST/JWST grants HST-GO-17128.028 and JWST-GO-05324.031,
awarded by the Space Telescope Science Institute (STScI), which
is operated by the Association of Universities for Research in
Astronomy, Inc., for NASA, under contract NAS5-26555.
This work is also funded in part by the Gordon and Betty Moore
Foundation through grant GBMF13900 to DOJ.

TLK acknowledges support from a Warwick Astrophysics prize
post-doctoral fellowship made possible thanks to a generous
philanthropic donation.

DM acknowledges a studentship funded by the Leverhulme
Interdisciplinary Network on Algorithmic Solutions.

AAM is supported by DoE award DE-SC0025599 and Cottrell
Scholar Award CS-CSA-2025-059 from Research Corporation
for Science Advancement. La Silla Schmidt Southern Survey access for AAM and NR was supported by Northwestern University and the Center for Interdisciplinary Exploration and Research in Astrophysics (CIERA).

MN is supported by the STFC
(grant no.~UKRI4107) and by the ERC
(grant no.~948381).

This research used resources of the National Energy Research
Scientific Computing Center (NERSC), a Department of Energy
User Facility using NERSC award HEP-ERCAP0037661.

RPS acknowledges FCT support under PhD grant 2024.03599.BD
with DOI 10.54499/2024.03599.BD.

JWT gratefully acknowledges support from the STFC through
grant ST/Y509474/1.

This work makes use of observations from the Asteroid
Terrestrial-impact Last Alert System (ATLAS). ATLAS is primarily
funded by NASA through grants NN12AR55G, 80NSSC18K0284, and
80NSSC18K1575 to search for near-Earth asteroids. The ATLAS
science products are made possible by contributions from the
University of Hawaii Institute for Astronomy, the University
of Oxford, Queen's University Belfast, the Space Telescope
Science Institute, the South African Astronomical Observatory,
and the Millennium Institute of Astrophysics (MAS), Chile.

Based on observations obtained with the ESO Schmidt telescope as part of the La Silla Schmidt Southern Survey. Major funding has been provided by the LS4 Founding Members: Northwestern University, Bar-Ilan University, Fermi National Accelerator Laboratory, Lawrence Berkeley National Laboratory, the Millennium Institute of Astrophysics, The Regents of the University of California, Berkeley, Tel Aviv University, University of Portsmouth Higher Education Corporation, and Yale University. Project operations are covered by: DESY, IN2P3, Institute of Space Sciences (ICE, CSIC), Lancaster University, Purdue University, Queen's University Belfast, Ruhr-Universität – Bochum, Stockholm University, Trinity College Dublin, University of Birmingham, and University of Southampton.

Based on observations collected at the European Organisation
for Astronomical Research in the Southern Hemisphere, Chile,
as part of ePESSTO+ (the advanced Public ESO Spectroscopic
Survey of Transient Objects), under ESO programme IDs
1103.D-0328, 106.216C, and 108.220C (PI: Inserra).

This work makes use of observations from the Gravitational-wave
Optical Transient Observer (GOTO). The GOTO project receives
support from the Monash--Warwick Alliance, the University of
Warwick, Monash University, the University of Sheffield,
the University of Leicester, Armagh Observatory \& Planetarium,
the National Astronomical Research Institute of Thailand (NARIT),
the Instituto de Astrof\'isica de Canarias (IAC), the University
of Portsmouth, the University of Turku, the University of
Birmingham, and the UK Science and Technology Facilities Council
(STFC) through grants ST/T007184/1, ST/T003103/1, and ST/Z000165/1.

This paper uses data that were obtained by The Legacy Surveys: the Dark Energy Camera Legacy Survey (DECaLS; NOAO Proposal ID 2014B-0404; PIs: David Schlegel and Arjun Dey), the Beijing-Arizona Sky Survey (BASS; NOAO Proposal ID 2015A-0801; PIs: Zhou Xu and Xiaohui Fan), and the Mayall z-band Legacy Survey (MzLS; NOAO Proposal ID 2016A-0453; PI: Arjun Dey). DECaLS, BASS and MzLS together include data obtained, respectively, at the Blanco telescope, Cerro Tololo Inter-American Observatory, National Optical Astronomy Observatory (NOAO); the Bok telescope, Steward Observatory, University of Arizona; and the Mayall telescope, Kitt Peak National Observatory, NOAO. NOAO is operated by the Association of Universities for Research in Astronomy (AURA) under a cooperative agreement with the National Science Foundation. Please see http://legacysurvey.org for details regarding the Legacy Surveys. BASS is a key project of the Telescope Access Program (TAP), which has been funded by the National Astronomical Observatories of China, the Chinese Academy of Sciences (the Strategic Priority Research Program "The Emergence of Cosmological Structures" Grant No. XDB09000000), and the Special Fund for Astronomy from the Ministry of Finance. The BASS is also supported by the External Cooperation Program of Chinese Academy of Sciences (Grant No. 114A11KYSB20160057) and Chinese National Natural Science Foundation (Grant No. 11433005). The Legacy Surveys imaging of the DESI footprint is supported by the Director, Office of Science, Office of High Energy Physics of the U.S. Department of Energy under Contract No. DE-AC02-05CH11231, and by the National Energy Research Scientific Computing Center, a DOE Office of Science User Facility under the same contract; and by the U.S. National Science Foundation, Division of Astronomical Sciences under Contract No.AST-0950945 to the National Optical Astronomy Observatory.

\end{acknowledgements}

\bibliographystyle{aa}
\bibliography{references}

\clearpage
\appendix
\onecolumn

\section{SALT3 fits}
\label{app:salt3_fits_alt}

\begin{figure}[ht!]
  \includegraphics[width=9cm]{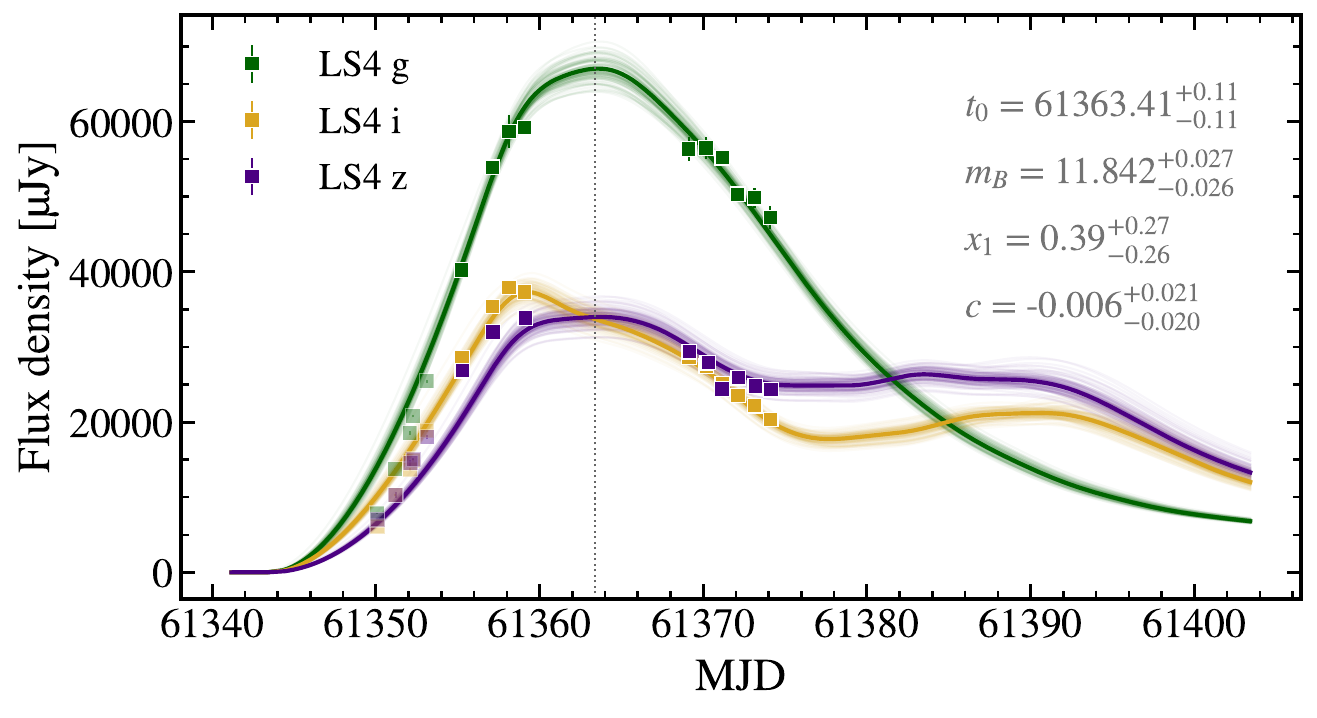}
  \includegraphics[width=9cm]{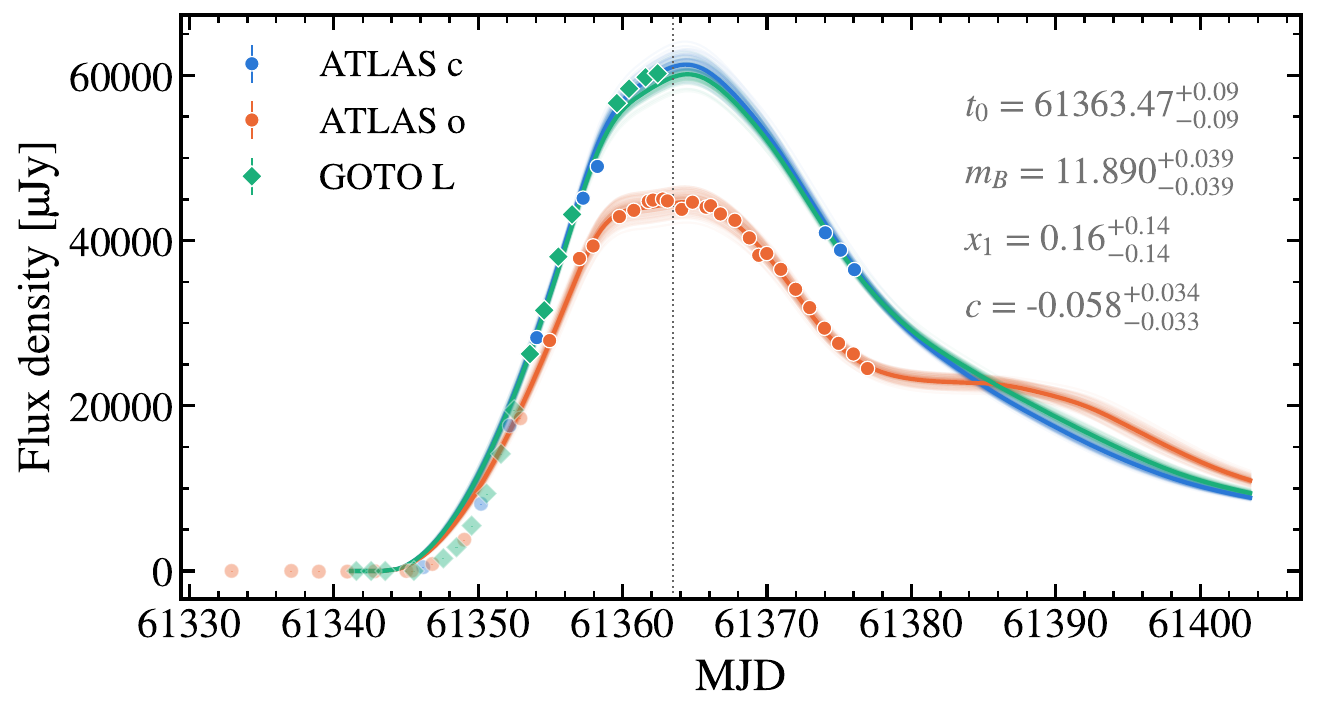}
  \caption{Same as Fig.~\ref{fig:salt3_fit} but with LS4 photometry only (left) and without LS4 (right).}
  \label{fig:salt3_fit_alt}
\end{figure}

In addition to fitting all available data, we also provide SALT3 fits to SN 2026ahvu without LS4 photometry and with LS4 only in Fig.~\ref{fig:salt3_fit_alt}.

\section{Spectral measurements}

We present the velocities and pEW for the \SiII\ 6355 \AA, \SiII\ 5972 \AA, and \CII\ 6580 \AA\ in Table \ref{table:spectral_prop_log} and the \CaII\ NIR triplet measurements in Table \ref{table:spectral_prop_log_2}.

\begin{table*}[!ht]
\caption{\SiII\ 6355, 5972 \AA\ and \CII\ 6580 velocity and pEW measurements of SN 2026ahvu.}
\label{table:spectral_prop_log}      
\centering      
\small
\begin{tabular}{l c c c c c c c c c c c c}          
\hline\hline                        
MJD & Phase & \SiII\ 6355 \AA\  & \SiII\ 6355 \AA\ & \SiII\ 5972 \AA\  & \SiII\ 5972 \AA\ & \CII\ 6580 \AA\ & \CII\ 6580 \AA\ \\   
&(d) &velocity (10$^3$ \kms) & pEW (\AA) &velocity (10$^3$ \kms) & pEW (\AA)&velocity (10$^3$ \kms) & pEW (\AA) \\
\hline                                    
61347.41 & \phase{61347.41} & 15.71$\pm$0.21 & 102.18$\pm$3.83 & 13.64$\pm$0.23 & 12.49$\pm$1.39 & 13.49$\pm$0.21 & 5.56$\pm$0.75 \\
61347.84 & \phase{61347.84} & 15.20$\pm$0.24 & 100.93$\pm$6.75 & 13.62$\pm$0.59 & 16.16$\pm$4.30 & $-$ & $-$ \\
61348.26 & \phase{61348.26} & 14.60$\pm$0.21 & 98.39$\pm$4.29 & 12.77$\pm$0.23 & 12.74$\pm$1.29 & 13.11$\pm$0.21 & 2.45$\pm$0.21 \\
61349.17 & \phase{61349.17} & 13.46$\pm$0.21 & 99.87$\pm$4.45 & 11.81$\pm$0.24 & 9.72$\pm$1.96 & 12.71$\pm$0.25 & 1.11$\pm$0.26 \\
61350.21 & \phase{61350.21} & 13.23$\pm$0.21 & 98.67$\pm$4.91 & 11.41$\pm$0.23 & 9.33$\pm$1.53 & 12.26$\pm$0.21 & 1.33$\pm$0.18 \\
61351.20 & \phase{61351.2} & 12.65$\pm$0.21 & 88.23$\pm$3.81 & 11.19$\pm$0.28 & 9.94$\pm$2.35 & 11.82$\pm$0.23 & 1.17$\pm$0.22 \\
61353.09 & \phase{61353.09} & 11.65$\pm$0.21 & 64.75$\pm$4.15 & 10.87$\pm$0.28 & 11.47$\pm$2.38 & 11.77$\pm$0.21 & 1.46$\pm$0.20 \\
61355.20 & \phase{61355.2} & 10.84$\pm$0.21 & 59.85$\pm$3.94 & 10.31$\pm$0.32 & 12.18$\pm$2.56 & 11.38$\pm$0.21 & 1.02$\pm$0.15 \\
61357.31 & \phase{61357.31} & 10.48$\pm$0.21 & 63.73$\pm$4.12 & 10.03$\pm$0.33 & 12.08$\pm$2.68 & 10.97$\pm$0.31 & 0.50$\pm$0.11 \\
61366.21 & \phase{61366.21} & 10.04$\pm$0.20 & 84.42$\pm$2.90 & 10.18$\pm$0.25 & 13.95$\pm$3.06 & $-$ & $-$ \\
61367.27 & \phase{61367.27} & 10.00$\pm$0.21 & 84.82$\pm$3.94 & 10.61$\pm$0.40 & 16.33$\pm$3.79 & $-$ & $-$ \\
61369.14 & \phase{61369.14} & 10.03$\pm$0.21 & 82.86$\pm$3.98 & 11.06$\pm$0.26 & 22.65$\pm$3.72 & $-$ & $-$ \\
61371.24 & \phase{61371.24} & 9.95$\pm$0.21 & 69.47$\pm$9.66 & 10.47$\pm$3.30 & 0.17$\pm$0.25 & $-$ & $-$ \\
\hline
\end{tabular}
\end{table*}

\begin{table*}[!ht]
\caption{\CaII\ NIR velocity and pEW measurements of SN 2026ahvu for the photospheric- and high-velocity features.}
\label{table:spectral_prop_log_2}      
\centering      
\small
\begin{tabular}{l c c c c c c c c c c c c c c}          
\hline\hline                        
MJD & Phase & \CaII\ NIR PVF & \CaII\ NIR PVF & \CaII\ NIR HVF & \CaII\ NIR HVF \\   
&(d)&velocity (10$^3$ \kms) & pEW (\AA)&velocity (10$^3$ \kms) & pEW (\AA) \\
\hline                                    
61347.41 & \phase{61347.41} & 15.06$\pm$0.26 & 230.40$\pm$16.67 & 24.21$\pm$0.36 & 109.96$\pm$5.69 \\
61347.84 & \phase{61347.84} & $-$ & $-$ & $-$ & $-$ \\
61348.26 & \phase{61348.26} & 14.37$\pm$0.23 & 201.77$\pm$7.84 & 22.99$\pm$0.24 & 109.60$\pm$3.60 \\
61349.17 & \phase{61349.17} & $-$ & $-$ & $-$ & $-$ \\
61350.21 & \phase{61350.21} & $-$ & $-$ & $-$ & $-$ \\
61351.20 & \phase{61351.2} & 11.33$\pm$0.21 & 80.97$\pm$3.60 & 19.62$\pm$0.22 & 85.08$\pm$3.50 \\
61353.09 & \phase{61353.09} & 10.73$\pm$0.22 & 51.12$\pm$2.78 & 19.72$\pm$0.24 & 44.14$\pm$3.25 \\
61355.20 & \phase{61355.2} & 9.85$\pm$0.22 & 42.19$\pm$3.03 & 19.71$\pm$0.34 & 32.25$\pm$3.78 \\
61357.31 & \phase{61357.31} & 9.41$\pm$0.22 & 39.91$\pm$3.21 & 19.64$\pm$0.46 & 24.70$\pm$3.82 \\
61366.21 & \phase{61366.21} & 9.42$\pm$0.21 & 90.46$\pm$2.74 & 16.02$\pm$0.42 & 26.97$\pm$3.10 \\
61367.27 & \phase{61367.27} & 9.31$\pm$0.23 & 100.15$\pm$10.36 & 15.34$\pm$0.54 & 47.43$\pm$10.54 \\
61369.14 & \phase{61369.14} & 9.51$\pm$0.20 & 122.59$\pm$2.44 & 16.41$\pm$0.25 & 36.18$\pm$3.62 \\
61371.24 & \phase{61371.24} & 9.72$\pm$0.20 & 152.11$\pm$2.50 & 17.05$\pm$0.25 & 41.88$\pm$2.94 \\
\hline
\end{tabular}
\end{table*}

\section{Alternative spectral comparison to simulations}

\begin{figure}[!ht]
    \centering
    \includegraphics[width=10cm]{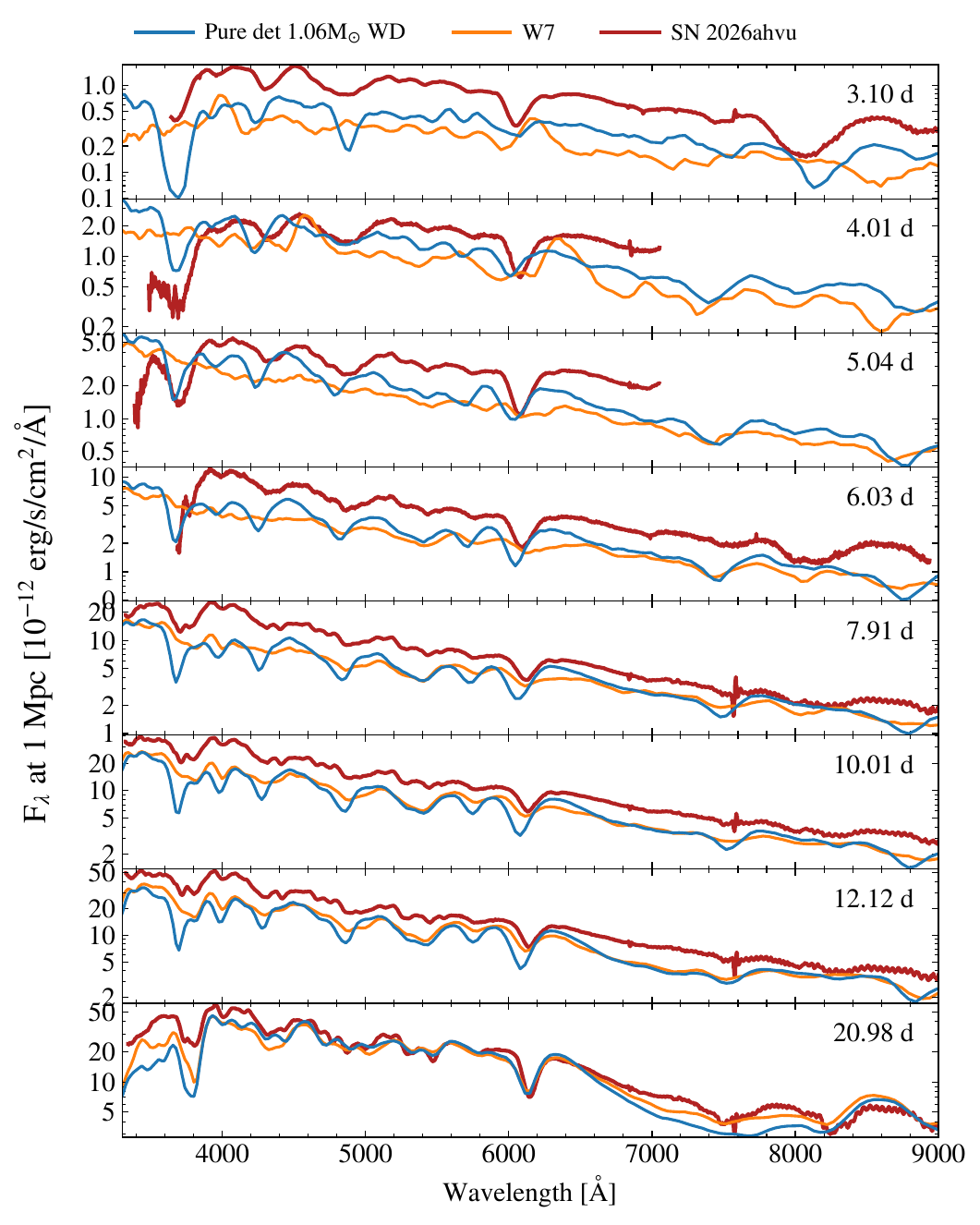}
    \caption{Same as Fig.~\ref{fig:model_spec_series} but with the observed spectra at a distance of 18.94 Mpc.}
    \label{fig:model_spec_series_18.94}
\end{figure}

The spectral simulations presented in Fig.~\ref{fig:model_spec_series_18.94} are shown for the distance of 18.94 Mpc.

\end{document}